\documentclass[twocolumn,twocolappendix,trackchanges]{aastex701}

\usepackage{placeins}
\usepackage{bm}
\usepackage{amsmath}
\graphicspath{{./}{image/}}

\shorttitle{Clustered Supernovae}
\shortauthors{Zhang et al.}

\begin{document}

\title{Clustered Supernovae in a Two-Phase Interstellar Medium}

\correspondingauthor{Mutian Zhang, Yuri Oku}

\author{Mutian Zhang}
\affiliation{Department of Physics, The University of Hong Kong,
Pokfulam Road, Hong Kong}
\affiliation{Theoretical Astrophysics, Department of Earth and Space Science, Graduate School of Science, The University of Osaka, 1-1 Machikaneyama, Toyonaka, Osaka, 560-0043, Japan}
\email[show]{lykzyy@connect.hku.hk}

\author[0000-0002-5712-6865]{Yuri Oku}
\affiliation{Theoretical Astrophysics, Department of Earth and Space Science, Graduate School of Science, The University of Osaka, 1-1 Machikaneyama, Toyonaka, Osaka, 560-0043, Japan}
\email[show]{oku@astro-osaka.jp}

\author[0000-0001-7457-8487]{Kentaro Nagamine}
\affiliation{Theoretical Astrophysics, Department of Earth and Space Science, Graduate School of Science, The University of Osaka, 1-1 Machikaneyama, Toyonaka, Osaka, 560-0043, Japan}
\affiliation{Theoretical Joint Research, Forefront Research Center, The University of Osaka, Toyonaka, Osaka 560-0043, Japan}
\affiliation{Kavli IPMU (WPI), UTIAS, The University of Tokyo, Kashiwa, Chiba 277-8583, Japan}
\affiliation{Department of Physics and Astronomy, University of Nevada, Las Vegas, 4505 S. Maryland Pkwy, Las Vegas, NV 89154-4002, USA}
\affiliation{Nevada Center for Astrophysics, University of Nevada, Las Vegas, 4505 S. Maryland Pkwy, Las Vegas, NV 89154-4002, USA}
\email[]{kn@astro-osaka.jp}

\begin{abstract}
Supernovae often explode in spatially and temporally clustered environments, producing superbubbles that evolve differently from isolated remnants. Using the GPU-accelerated Eulerian hydrodynamics code GAMER-2, we perform three-dimensional hydrodynamic simulations of superbubbles in a two-phase interstellar medium, focusing on the effects of the explosion interval and spatial distribution of explosion sites. Based on shell-formation scales from our single-supernova simulations, we derive piecewise fits for superbubble radial momentum and radius. The late-time evolution is well described by a momentum-driven model. We characterize its momentum growth using a dimensionless coefficient $A_{\rm c}$, defined by $p_{\rm bubble}/p_{\rm sf}=A_{\rm c}(t/t_{\rm sf})$, where $p_{\rm sf}$ is the radial momentum at shell formation and $t_{\rm sf}$ is the shell-formation time. We find $A_{\rm c}\propto\Delta t_{\rm SN}^{0.14}$, indicating a weak increase with the absolute interval between supernovae, but no clear correlation with the tested measures of energy-injection continuity. Shorter intervals produce a more fragmented shell--bubble interface and stronger interface cooling, reducing the momentum contributed by each supernova. For explosion sites randomized within a radius $R_{\rm rand}$, the superbubble radial momentum approximately converges to the colocated-injection result once $R_{\rm bubble}\gtrsim10R_{\rm rand}$. This yields a convergence criterion relating the spatial extent of a stellar association to its number of supernovae and ambient density: $N_{\rm SN}>1.9\times10^{-6}(R_{\rm rand}/1\,{\rm pc})^5n_0^{1.25}$. We also test the effect of thermal conduction on superbubble evolution. These tests show that efficient mixing reduces the sensitivity of superbubble dynamics to explicit conduction in a two-phase medium, whereas conduction substantially affects the final radial momentum in a single-phase medium.
\end{abstract}


\section{Introduction}

Supernova (SN) feedback is one of the most important physical processes in galaxy evolution \citep[e.g.,][]{Hopkins2014,Naab2017,Dekel1986}. At the end of their lives, massive stars release a characteristic energy of $10^{51}\,{\rm erg}$ as SNe, driving shocks that heat and accelerate the surrounding interstellar medium (ISM) \citep{KimOstriker2015,Martizzi2015}. Hot bubbles produced by SNe constitute the hot phase of the multiphase ISM \citep{McKeeOstriker1977}, while the injected momentum is an important source for sustaining turbulence in the cold neutral medium (CNM) and warm neutral medium (WNM) \citep{Elmegreen2004}. In addition, SN feedback regulates star formation through thermal and mechanical feedback \citep{MacLow2004,Oku2022}, and non-thermal components such as cosmic rays \citep{bieri2025,Farcy2022}. Metals synthesized by SNe \citep{Nomoto2013} and galactic winds also strongly affect the chemical evolution of galaxies and the circumgalactic medium (CGM) \citep{Veilleux2005,Tumlinson2017}. Therefore, accurately understanding how SNe deposit energy, mass, and momentum into the ISM is fundamental for modeling galaxy formation and evolution.
 
However, many galaxy-scale simulations lack sufficient resolution to resolve the cooling and shell-formation scales of individual SNRs over the full range of ISM environments. SN feedback is therefore often implemented using subgrid prescriptions \citep{Navarro1993,Martizzi2015,Hopkins2018}. Constructing reliable subgrid models requires high-resolution simulations that resolve the Sedov--Taylor (ST) stage of SNR evolution. During the ST stage, thermal and kinetic energies are converted into each other, and most of the radial momentum is established \citep{KimOstriker2015}.

In a uniform medium, the evolution of an SNR is relatively well understood \citep{Woltjer1972,Draine2011}. At early times, the remnant approximately follows the adiabatic Sedov--Taylor solution \citep{Sedov1959,Taylor1950}. As the post-shock gas cools, a dense shell forms and the remnant enters a pressure-driven snowplow (PDS) phase, followed by a momentum-conserving snowplow (MCS) stage. By performing 3D hydrodynamic simulation of SNR in a uniform medium \citet{KimOstriker2015} showed that, compared with the idealized PDS solution, the post-shell-formation pressure in realistic remnants declines more rapidly, the energy-loss rate is larger, and the momentum growth is much smaller. As a result, the terminal momentum is only about 50\% larger than the momentum at shell formation.

However, the real ISM is not uniform. The neutral ISM shaped by radiative cooling, photoelectric heating, and turbulence usually develops a two-phase structure in which CNM and WNM coexist \citep{Field1965,Field1969,Wolfire1995}. The cold phase has high density and a small volume filling fraction, whereas the warm phase has lower density and fills most of the volume \citep{Kim2023}. When an SN shock propagates through such an inhomogeneous medium, it encounters both low-density channels and high-density clouds: the shock can expand rapidly through low-density regions \citep{kocjan2026}, while undergoing strong radiative cooling in dense structures \citep{OstrikerMcKee1988,Guo2025,CowieMcKee1981}. This multiphase structure may substantially modify the hot-gas mass, radiative energy losses, shell formation, and momentum-growth history. Therefore, describing SNR evolution using only the mean density may be insufficient.

Recent studies have further suggested that, in a two-phase medium, even before radiative cooling in the shell becomes significant, evaporation and cooling at the interface between the hot gas and the cold clouds can already enhance energy losses and reduce the final momentum \citep{Guo2025}. For superbubbles driven by multiple SNe, similar mass and energy exchange at the shell--bubble interface may also strongly affect the post-shell-formation evolution. Two key mechanisms govern transport across cold--hot interfaces: turbulent mixing and thermal conduction. Hydrodynamic instabilities can entrain cold cloud or shell material into the hot phase, producing intermediate-temperature mixed gas that cools efficiently, whereas thermal conduction transports energy down temperature gradients and can drive evaporation and mass loading of cold gas \citep{Badjin2016,ElBadry2019}. These interface processes modify the mass, density of the hot phase, and cooling rate at the interface and thereby influence the thermal and dynamical evolution of individual SNRs \citep{Steinwandel2020} and superbubbles \citep{Lancaster2021}.

The efficiency of multiple-SN feedback first depends on the temporal clustering of explosions. If the interval between SNe, $\Delta t_{\rm SN}$, is much shorter than the shell-formation time $t_{\rm sf}$ \citep{Kim2017} or PDS-phase ending time $t_{\rm PDS}$ \citep{Oku2022} of an individual SNR, subsequent explosions occur inside a hot bubble that has not yet cooled; this regime is referred to as the continuous limit. In contrast, if $\Delta t_{\rm SN}$ is longer, each SN evolves more independently, corresponding to the discrete limit.

In addition to temporal clustering, the spatial distribution of consecutive SNe also affects superbubble formation and evolution. Most massive stars form in star clusters or OB associations \citep{Naab2017}. Compact clusters have characteristic sizes of only a few parsecs, while OB associations have typical sizes of about $R\approx \sqrt{2}\sigma_{\rm i}\approx70\,{\rm pc}$ and can in some cases extend to around $100\,{\rm pc}$ \citep{Ward2020,Quintana2026}. Many numerical experiments inject multiple SNe at a single fixed position to model idealized multiple-SN feedback \citep[e.g.,][]{KimOstriker2015,Kim2017,ElBadry2019,Oku2022}. 
In reality, however, massive stars have a finite spatial distribution, causing different SNe to explode away from the cluster center. If subsequent SNe still occur inside the hot bubble created by earlier explosions, their energy and momentum can be efficiently deposited into a common superbubble \citep{Yadav2017}. Conversely, if the explosion sites are too widely separated, each SN may evolve individually in ISM that has not been disturbed. The spatial randomness of SN explosion sites is therefore another key factor determining whether multiple SNe can efficiently form a coherent superbubble.

In this work, we systematically study the evolution of individual and multiple SNe in a two-phase ISM. We construct an isobaric two-phase ISM background, and simulate the evolution of individual SNRs in this medium. We measure the shell-formation quantities and final momentum, and examine their dependence on environment parameters and SN energy. We then simulate superbubbles driven by consecutive SNe and investigate how the explosion interval and spatial discreteness affect the radius and momentum evolution. Finally, by switching thermal conduction on and off, we compare its effects for individual SNe and multiple SNe in both uniform and two-phase ISM.

The remainder of this paper is structured as follows. Section~\ref{sec:method} describes the numerical methods. Section~\ref{sec:single_sn} examines the evolution of individual SNRs. Section~\ref{sec:multiple_sn} investigates superbubbles driven by successive SNe and their dependence on the explosion interval. Section~\ref{sec:random_center} examines the effect of randomized explosion sites on superbubble radial momentum. Section~\ref{sec:feedback_model} presents a supernova feedback model for isolated-galaxy and cosmological simulations. Sections~\ref{sec:discussion} and~\ref{sec:summary} discuss and summarize our main conclusions, respectively. The appendices examine the effects of thermal conduction, present resolution convergence tests, and review analytic descriptions of individual SNRs and superbubbles.

\section{Numerical Method}\label{sec:method}

We performed three-dimensional hydrodynamic simulations using GAMER-2, a GPU-accelerated Adaptive MEsh Refinement code \citep{Schive2018}. GAMER-2 solves the hydrodynamic Euler equations with a second-order unsplit CTU Godunov scheme, PPM reconstruction, and an HLLC Riemann solver. In this work, we include radiative cooling, photoelectric heating, and explicit thermal conduction. However, we do not include self-gravity, cosmic rays, or magnetic fields. The spatial resolution was fixed and uniform across the simulation box with periodic boundary conditions, and we did not use adaptive or static mesh refinement.

The governing equations are as follows.
\begin{align}
\frac{\partial \rho}{\partial t} + \nabla\cdot(\rho\bm{v}) &= 0,\\
\frac{\partial \rho\bm{v}}{\partial t} + \nabla\cdot(\rho\bm{v}\bm{v}+P) &= 0,\\
\frac{\partial E}{\partial t} + \nabla\cdot[(E+P)\bm{v}] &= -\rho\mathcal{L} + \nabla\cdot(\kappa_{\rm eff}\nabla T),
\end{align}
where $\rho\mathcal{L}$ is the net cooling rate per unit volume, and $\nabla\cdot(\kappa_{\rm eff}\nabla T)$ denotes the thermal conduction term.

For a monatomic ideal gas, we adopt a ratio of specific heats $\gamma=5/3$. Assuming a helium abundance of 10\%, the hydrogen-nucleus number density is
\begin{equation}
n_{\rm H} = \frac{\rho}{1.4m_{\rm H}}.
\end{equation}
For a purely neutral gas, we calculate the temperature as
\begin{equation}
T = \frac{P}{1.1n_{\rm H}k_{\rm B}}.
\label{eq:tem_close}
\end{equation}

Following \citet{KimOstriker2015} and \citet{Oku2022}, we implement radiative cooling and photoelectric heating. The net cooling rate per unit volume is
\begin{equation}
\rho\mathcal{L} \equiv n_{\rm H}\left[n_{\rm H}\Lambda(T)-\Gamma\right].
\end{equation}
For the cooling function $\Lambda(T)$, we adopt the analytical fitting formula of \citet{Kobayashi2023} at $T<10^4\,{\rm K}$ and the tabulated cooling rates from \citet{SutherlandDopita1993} (their Table 6) for $T>10^4\,{\rm K}$. Logarithmic interpolation in temperature is utilized to ensure continuity across the entire range. Metallicity dependence is omitted in the low-temperature regime but is logarithmically interpolated in the high-temperature branch. Heating is applied exclusively at $T<10^4\,{\rm K}$ and is expressed as
\begin{equation}
\frac{\Gamma}{\Gamma_0} = \frac{\langle n_{\rm H}\rangle}{2\,{\rm cm}^{-3}},
\end{equation}
where $\langle n_{\rm H}\rangle$ is the mean hydrogen-nuclei number density of the interstellar medium (ISM) and $\Gamma_0=2\times10^{-26}\,{\rm erg\,s^{-1}}$. We impose a temperature floor of 10 K.

The cooling function is integrated using an operator-split, fully implicit scheme with cell-by-cell subcycling, following \citet{Townsend2009}. The subcycling timestep is determined by limiting the temperature change within each substep to a factor of two:
\begin{equation}
0.5T_{\rm old} < T_{\rm new} < 2T_{\rm old}.
\end{equation}
If this condition is not satisfied, the timestep is successively halved, up to a maximum of ten times. We have compared this implicit scheme with the exact integration method proposed by \citet{Townsend2009} and find good agreement: the resulting SNR radius and radial momentum differ by less than $1\%$. We nevertheless adopt the implicit scheme because, in the low-temperature regime, the temporal evolution function depends on both $T$ and $n_{\rm H}$, making it computationally expensive to reconstruct the density-dependent temporal evolution function (TEF) for individual cells at each cooling update.

We implement explicit thermal conduction following  \citet{ElBadry2019} and \citet{Oku2022}. For gas below and above $T=6.6\times10^4\,{\rm K}$, we adopt the conductivity due to neutral-atom collisions \citep{Parker1953} and the conductivity of an ionized hydrogen plasma \citep{Spitzer1962} respectively:
\begin{align}
\kappa_{\rm p} &= 2.5\times10^5 T_4^{1/2}\ {\rm erg\,s^{-1}\,cm^{-1}\,K^{-1}},\\
\kappa_{\rm s}&=\frac{1.70\times 10^{11} T_7^{5/2}}{1+0.029\ln\!\left(T_7 n_{e,-2}^{-1/2}\right)}\ {\rm erg\,s^{-1}\,cm^{-1}\,K^{-1}},
\end{align}
where $T_4=T/(10^4\,{\rm K})$ and $T_7=T/(10^7\,{\rm K})$. The electron number density $n_e$, with $n_{e,-2}=n_e/10^{-2}\,{\rm cm}^{-3}$, is obtained by interpolating the \citet{SutherlandDopita1993} table as a function of metallicity. To maintain energy conservation, the temperature and number density at cell interfaces are evaluated using arithmetic averages of neighboring cell-centered values.

To account for energy flux saturation, the effective conductivity is
\begin{equation}
\kappa_{\rm eff} =
\left(
\frac{1}{\kappa}+
\frac{|\nabla T|}{q_{\max}}
\right)^{-1},
\end{equation}
where
\begin{equation}
q_{\max} = \frac{3}{2}\rho c_{\rm s,iso}^3,
\end{equation}
is the saturated conductive heat flux \citep{ElBadry2019}. And $c_{\rm s,iso}$ is the local isothermal sound speed. For numerical stability, we impose a conduction timestep constraint motivated by the CFL condition \citep{Courant1928}:
\begin{equation}
\Delta t_{\rm cond}
=
\frac{C_{\rm CFL}}{2}
\frac{\rho k_{\rm B}\Delta x^2}
{(\gamma-1)\mu m_{\rm H}\kappa_{\rm eff}} ,
\end{equation}
with $C_{\rm CFL}=0.3$. In addition, we limit the internal-energy change caused by thermal conduction within a single timestep to be at most a factor of two,
\begin{equation}
\Delta t_{\rm e}
=
\begin{cases}
\displaystyle
f_{\rm cool}\,
\frac{e_{\rm int}-e_{\rm floor}}
{-\dot e_{\rm cond}},
& \dot e_{\rm cond}<0, \\[1.2em]
\displaystyle
f_{\rm heat}\,
\frac{\max(e_{\rm int},e_{\rm floor})}
{\dot e_{\rm cond}},
& \dot e_{\rm cond}>0, \\[1.2em]
\end{cases}
\end{equation}
where \(e_{\rm int}\) is the internal energy of the gas, \(e_{\rm floor}\) is the imposed internal energy floor, and \(\dot e_{\rm cond}\equiv -\nabla\cdot\mathbf{q}\) is the local change rate of the internal energy due to thermal conduction, with $f_{\rm cool}=0.5$ and $f_{\rm heat}=1$. To prevent excessively small timesteps, we also impose an upper limit on the conductivity:
\begin{equation}
\kappa_{\max}
=
1.8\times 10^{12}
\left(
\frac{n_{\rm H}}{1\,{\rm cm}^{-3}}
\right)\
{\rm erg\,s^{-1}\,cm^{-1}\,K^{-1}}.
\end{equation}
To construct a two-phase ISM background, we generate initial turbulent velocity fields following \citet{Oku2022}. Unlike \citet{Oku2022}, we start from a uniform temperature field with $T=1448.3\,{\rm K}$, corresponding to thermal equilibrium between photoelectric heating and radiative cooling at the initial gas density, and allow the turbulence to decay for a sufficiently long time, of order $10^2\,{\rm Myr}$, until all cells in the box have radial velocity $v_r<1\,{\rm km\,s^{-1}}$. Owing to thermal instability, the ISM evolves into an isobaric two-phase state. Following the definitions adopted by \citet{KimOstriker2015}, we define the cold neutral medium (CNM) as gas with $T<184\,{\rm K}$ and the warm neutral medium (WNM) as gas with $T>5050\,{\rm K}$.

For backgrounds with mean hydrogen number densities $n_{\rm H}=0.1$, $1$, and $10\,{\rm cm}^{-3}$, the relaxed CNM accounts for approximately $77$--$81\%$ of the gas mass and $5.6$--$7.4\%$ of the volume, with mean number densities of $1.03$, $11.9$, and $145\,{\rm cm}^{-3}$, respectively; the corresponding WNM accounts for approximately $12$--$17\%$ of the gas mass and $80$--$92\%$ of the volume, with mean number densities of $0.0151$, $0.160$, and $1.80\,{\rm cm}^{-3}$, respectively.

To satisfy the injection radius convergence criterion of \citet{KimOstriker2015}, we inject $10^{51}\,{\rm erg}$ of thermal energy and $1\,M_\odot$ of mass for each supernova uniformly into all cells whose centers satisfy $r_{\rm center}\le r_{\rm init}$. Here $r_{\rm center}$ is the distance from the cell center to the explosion site, and $r_{\rm init}$ is the radius enclosing $1\,M_\odot$ of gas. The injection radius is computed on the fly at the moment of injection. For numerical stability, the timestep is limited to be no greater than $23\,{\rm yr}$ during the first 0.01 Myr after each supernova event.

We define hot gas as those with $T>10^5\,{\rm K}$, and shell gas as those with $T\leq10^5\,{\rm K}$ and radial velocity $v_r>1\,{\rm km\,s^{-1}}$. We define the supernova remnant (SNR)  as the union of the hot gas and the shell gas. We measure the total energy $E_{\rm tot}$, thermal energy $E_{\rm th}$, kinetic energy $E_{\rm kin}$, and total radial momentum $p_{\rm snr}$ within the SNR. We also measure the hot-gas and shell-gas masses, $M_{\rm hot}$ and $M_{\rm shell}$, and the mean hot-gas pressure $P_{\rm hot}$.

To follow the evolution of the SNR radius, we adopt a definition similar to that of \citet{Oku2022}. However, because the spherical symmetry of the SNR evolution is broken in a two-phase ISM, we define the SNR radius as the volume-equivalent radius of the largest closed surface satisfying the following criteria: (i) $v_r>3\,{\rm km\,s^{-1}}$, and (ii) $t_{\rm dens}<4t_{\rm sc}$. Here $t_{\rm dens}=\rho/\dot{\rho}$ characterizes the density-evolution timescale, and $t_{\rm sc}=\Delta x/c_s$ is the sound-crossing time across one cell. In addition, we also record the volume-equivalent radius of the hot gas, $R_{\rm hot}=\left(\frac{3}{4\pi}V_{\rm hot}\right)^{1/3}$, and radial momentum of the full box $p_{\rm box}$.

\section{Simulation Results}

\subsection{Single Supernova in a Two-Phase ISM}\label{sec:single_sn}

We first simulate a single supernova in a two-phase ISM as a benchmark. For mean ISM hydrogen-nucleus densities $\langle n_{\rm H}\rangle=0.1$, 1, and $10\,{\rm cm}^{-3}$, we adopt spatial resolutions $\Delta x=6$, 3, and 1 pc, respectively, in order to satisfy the approximate convergence criterion of \citet{KimOstriker2015} in the CNM. We also study how SNR evolution depends on metallicity. For each ISM density, we set $Z/Z_\odot=1$, $10^{-1}$, $10^{-2}$, $10^{-3}$, and 0, giving 15 parameter combinations. For each combination, we repeat the experiment with five fixed turbulent seeds (75 runs in total). In the following analysis, we use the median over the five runs.

\begin{figure*}
    \centering
    \includegraphics[width=\textwidth, height=0.8\textheight, keepaspectratio,]{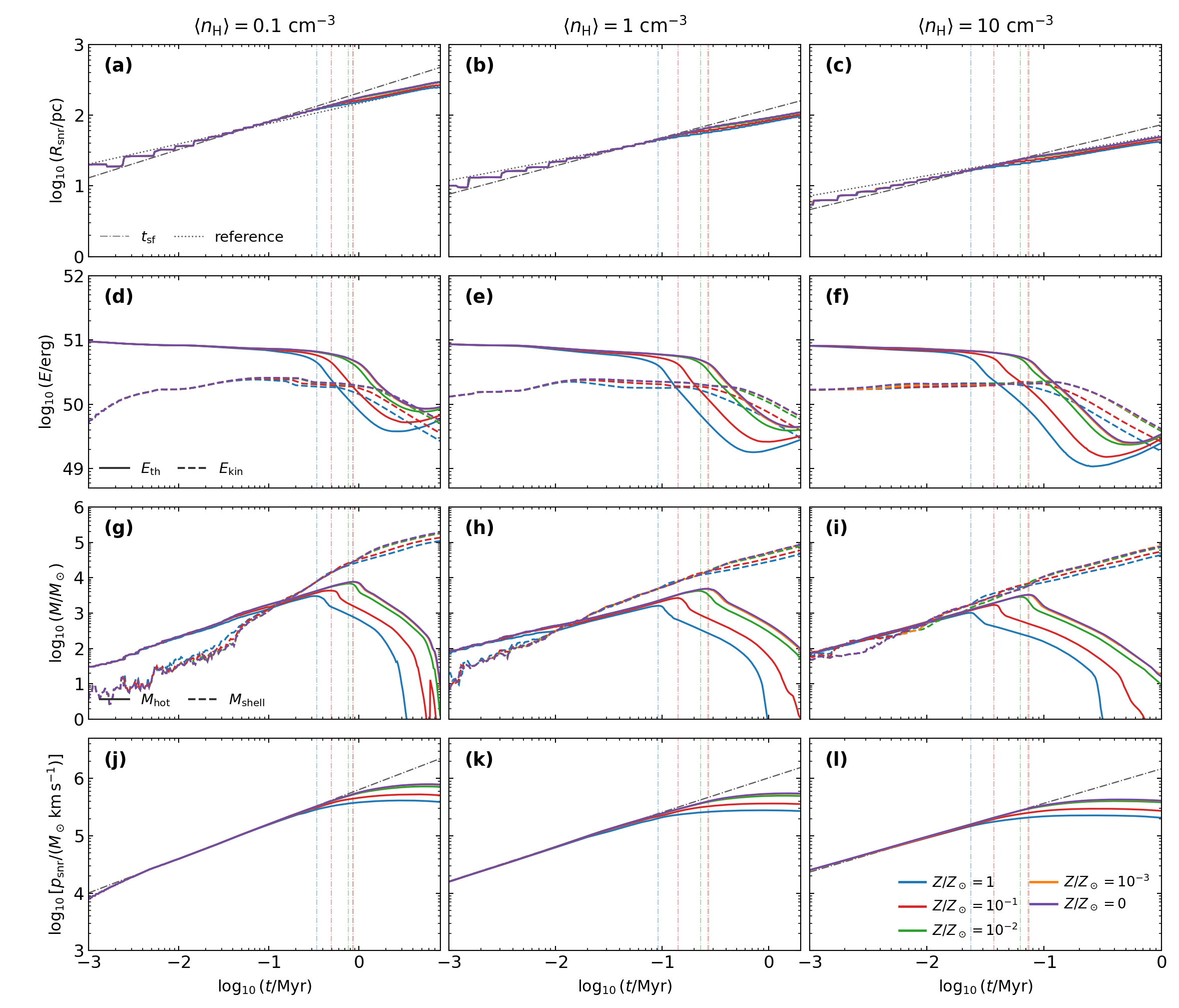}
    \caption{Time evolution of the radius (top row), energy (second row), mass (third row), and momentum (fourth row) of the single-supernova remnants in the two-phase ISM. Left column: $\langle n_{\rm H}\rangle=0.1\,{\rm cm}^{-3}$. Middle column: $\langle n_{\rm H}\rangle=1\,{\rm cm}^{-3}$. Right column: $\langle n_{\rm H}\rangle=10\,{\rm cm}^{-3}$. Blue, red, green, orange, and purple lines denote the models with $Z/Z_{\odot}=1, 10^{-1}, 10^{-2}, 10^{-3}$, and $0$, respectively. We show here the median over five simulations. Vertical dashed lines indicate the shell-formation time in each run. The gray dash-dot lines and dotted lines in panels~(a)--(c) show $R \propto t^{2/5}$ (Eq.~(\ref{eq:R_evoST_Phase_theory})) and $R \propto t^{2/7}$ (Eq.~(\ref{eq:R_evoPDS_theory})) respectively; the gray dashed lines in panels~(j)--(l) show $p \propto t^{3/5}$ (Eq.~(\ref{eq:p_evoST_Phase_theory})).}
    \label{SIngleSN_1e51sweep}
\end{figure*}

Figure~\ref{SIngleSN_1e51sweep} shows the time evolution of the SNR radius, energy, mass, and radial momentum. The plotted values are medians over five simulations. The vertical dashed lines mark the shell-formation time. Here we define the shell-formation time as the moment when $M_{\rm hot}$ reaches its maximum value; see Appendix \ref{sec:analytic_theory} for details.

The step-like feature in the early-time radius evolution arises from the algorithm used to identify the SNR boundary. We first identify the spherical shell with the smallest radius for which all cells satisfy criterion (i). Within the region enclosed by this shell, we then select the outermost cell along each direction that satisfies criterion (ii). These cells define a closed boundary, and the enclosed volume is used to calculate the volume-equivalent radius of the SNR. As the remnant expands, the radius of the shell selected using criterion (i) can change discontinuously, abruptly changing the search region for criterion (ii). This can produce corresponding jumps in the enclosed volume and hence in the measured SNR radius, giving rise to the step-like feature seen at early times, which is not a genuine physical phenomenon.

In the two-phase ISM, the CNM is confined to dense cloudlets distributed in a mosaic pattern. During the early stages of SNR evolution, turbulent mixing and thermal conduction at cold-cloud interfaces lead to evaporation and non-negligible energy loss \citep{Guo2025} (see Appendix~\ref{sec:conduction}), such that the evolution is no longer strictly adiabatic. Consequently, the shock radius grows slightly more slowly than predicted by the classical Sedov--Taylor solution (Eq.~(\ref{eq:R_evoST_Phase_theory})). Nevertheless, the radial momentum remains well described by the analytic solution (Eq.~(\ref{eq:p_evoST_Phase_theory})), indicating that these early radiative losses introduce only a modest deviation from the ST dynamics.

The early evolution of radius and momentum has only weak metallicity dependence. Even though cooling is non-negligible from the beginning, metallicity has little effect during this stage. By contrast, metallicity significantly affects the shell-formation time: higher metallicity leads to more efficient cooling and thus earlier shell formation. This trend is consistent across all ISM densities. The mean ISM density also affects shell formation mainly through cooling. For the same injected SN energy, a denser background has a shorter cooling time, so the shell forms earlier.

After shell formation, the momentum evolution is similar to that described by \citet{KimOstriker2015}. The final momentum is approximately 1.45 times the momentum at shell formation. We define the final momentum as the maximum radial momentum reached during the simulation.

After a dense shell forms, cooling is greatly enhanced and the total energy drops rapidly. The hot-gas mass begins to decrease, while the shell mass continues to increase. Since the hot gas inside the shell moves faster than the shell itself, hot gas gradually accumulates at the shell--bubble interface. Because of thermal conduction and strong nonlinear instabilities, substantial heat exchange occurs between the dense shell and the hot interior, with heat flowing from the hot gas into the dense, cold shell. This causes the shell gas to evaporate, producing inflows that contribute mass to the hot phase. Compared to simulations without thermal conduction in Appendix~\ref{sec:conduction}, the hot-gas mass declines more slowly after shell formation, the bubble interior remains denser, and the hot gas cools more efficiently as a whole, eventually reaching a temperature close to the equilibrium temperature of the background ISM. However, after shell formation the effect of thermal conduction on the dynamical evolution of the SNR is negligible. The dynamical differences between the conduction and non-conduction models are mainly established before shell formation.

\begin{figure*}
    \centering
    \includegraphics[width=\textwidth, height=0.6\textheight, keepaspectratio]{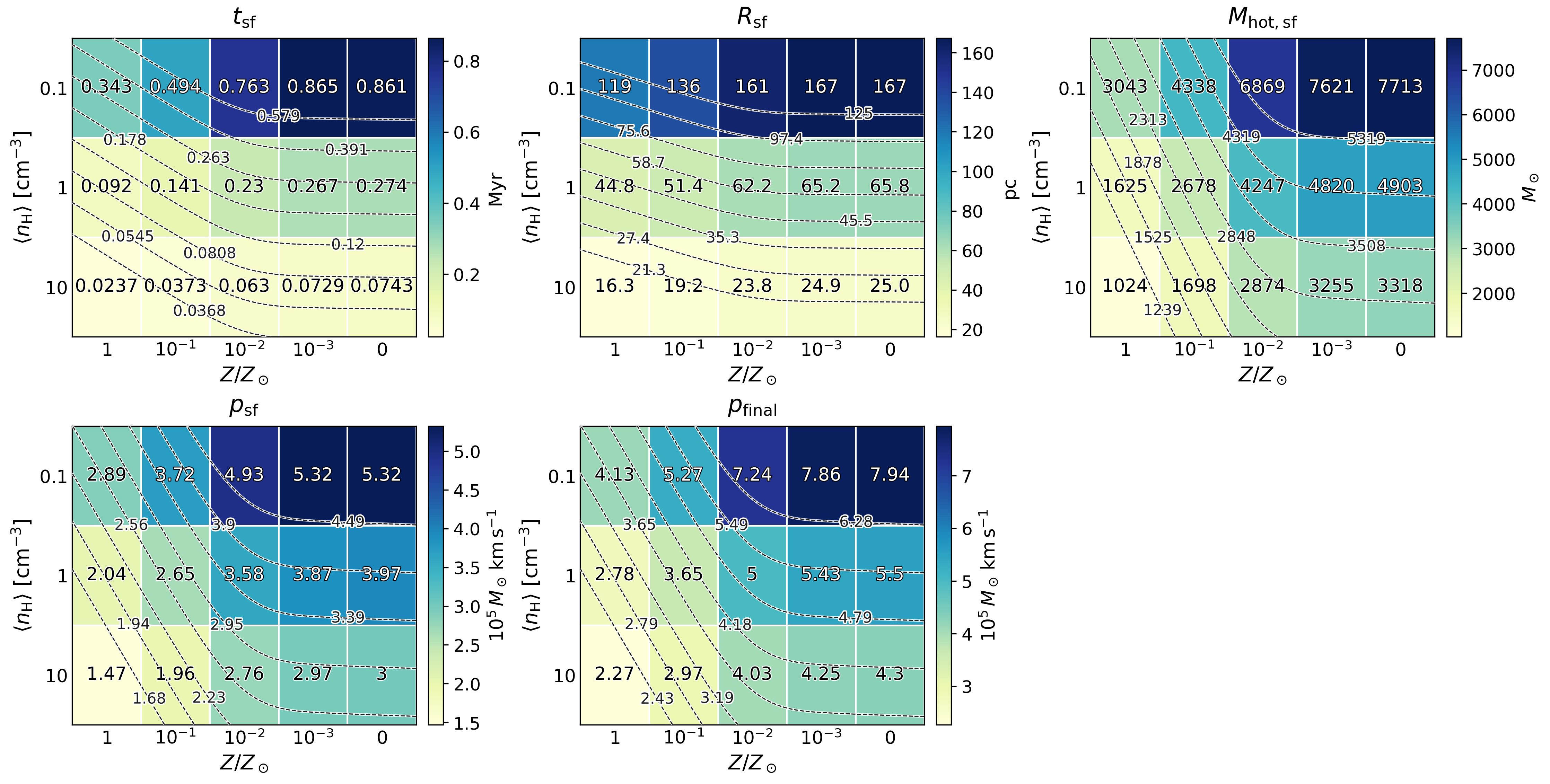}
    \caption{Time (upper left), radius (upper middle), hot-gass mass (upper right), and momentum (lower left) at the shell formation, and final radial momentum (lower middle) of the single-supernova remnants in a two-phase ISM as a function of the mean ISM density and metallicity. The dashed contours are calculated from the fitting relations in Eqs.~(\ref{eq:singleSN_tsf})--(\ref{eq:singleSN_pfinal}) and illustrate the dependence of these quantities on the mean ISM density and metallicity.}
    \label{SIngleSN_generalpar_table}
\end{figure*}

Figure~\ref{SIngleSN_generalpar_table} shows the median values of general physical quantities at shell formation, as well as the final momentum, across the parameter grid.

We vary the injected energy to examine how the characteristic quantities of SNR dynamical evolution depend on the supernova energy. We consider injected energies of $2\times10^{50}$, $5\times10^{50}$, $2\times10^{51}$, and $5\times10^{51}\,{\rm erg}$. For each energy, we use three mean ISM hydrogen-nucleus densities, five metallicities, and five fixed turbulent seeds (300 runs in total). Except for the injected energy, all settings are identical to those in the fiducial $E_{\rm SN}=10^{51}\,{\rm erg}$ runs.

The evolutionary patterns of the SNRs are highly consistent across different injected energies. The growth patterns of the radius and radial momentum, including their dependencies on environmental parameters, are all similar to those in the fiducial runs. The power-law fits for the characteristic quantities are
\begin{align}
t_{\rm sf}
&=
0.089\,{\rm Myr}
\,E_{\rm 51}^{0.21}
n_{\rm 0}^{-0.54}
\Lambda_{6,-22}^{-0.34},
\label{eq:singleSN_tsf}
\\
R_{\rm sf}
&=
43\,{\rm pc}\,
E_{\rm 51}^{0.26}
n_{\rm 0}^{-0.41}
\Lambda_{6,-22}^{-0.13},
\label{eq:singleSN_rsf}
\\
M_{\rm hot,sf}
&=
1.5\times10^{3}\,M_\odot\,
E_{\rm 51}^{0.77}
n_{\rm 0}^{-0.17}
\Lambda_{6,-22}^{-0.35},
\label{eq:singleSN_mhotsf}
\\
p_{\rm sf}
&=
2.0\times10^{5}\,M_\odot\,{\rm km\,s^{-1}}\,
E_{\rm 51}^{0.90}
n_{\rm 0}^{-0.13}
\Lambda_{6,-22}^{-0.22}.
\label{eq:singleSN_psf}
\end{align}
where $E_{\rm 51}={E_{\rm SN}}/({10^{51}\,{\rm erg}})$, $n_{\rm 0}= n_{\rm H}/({1\,{\rm cm}^{-3}})$, and $\Lambda_{6,-22}$ is the value of the cooling function at $T=10^6\,{\rm K}$, as defined in Equation~(\ref{eq:Lambda6,22}).
The parameter dependences of these shell-formation quantities are broadly consistent with the Sedov--Taylor solution in a uniform medium (Eqs.~(\ref{eq:t_sf_theory}), (\ref{eq:R_sf_theory}) and (\ref{p_sf_theory})). In a two-phase ISM, however, most of the volume is occupied by diffuse WNM, while dense cold clouds have only a limited impact on the pre-shell-formation dynamics. Consequently, the early-time energy losses of the SNR are substantially lower than those expected for expansion in a uniform ambient medium. The shell-formation time is therefore delayed by roughly a factor of two, and the shell-formation radius also increases by about a factor of two. The radial momentum at shell formation is still well described.

We define the final momentum as the maximum radial momentum reached during the evolution. Because the simulations are evolved for a sufficiently long time, almost all runs reach this maximum. Its power-law fit is
\begin{align}
p_{\rm final}
&=
2.9\times10^{5}\,M_\odot\,{\rm km\,s^{-1}}\,
E_{\rm 51}^{0.86}
n_{\rm 0}^{-0.12}
\Lambda_{6,-22}^{-0.21}.
\label{eq:singleSN_pfinal}
\end{align}
Compared with the radial momentum at shell formation, the final radial momentum shows nearly the same dependence on the environmental parameters, and its dependence on the supernova energy is also very similar. The post-shell-formation momentum evolution is almost insensitive to both the environment and the supernova energy. Across all simulations, the final momentum is approximately $1.45$ times the shell-formation momentum.

\subsection{Multiple Supernovae in a Two-Phase ISM}\label{sec:multiple_sn}

We perform 105 simulations with the parameters listed in Table~\ref{MultiSN_run_par}. The resolutions are the same as in the previous section. In each simulation, ten supernovae are repeatedly injected at the box center with time intervals $\Delta t_{\rm SN}$. All simulations use a two-phase, isobaric ISM with thermal conduction enabled.
\begin{table}
\centering
\caption{Parameter grid for the multiple-supernova simulations. $\langle n_{\rm H}\rangle$ is the mean hydrogen number density of the ISM; $\Delta x$ is the spatial resolution; $Z/Z_\odot$ is the metallicity relative to solar; and $\Delta t_{\rm SN}$ is the time interval between successive supernovae. The pairs specify each number density and its corresponding resolution.}
\label{MultiSN_run_par}
\fontsize{8.5}{10.5}\selectfont
\begin{tabular}{@{}ll@{}}
\hline
\hline
Parameter & Value\\
\hline
$\langle n_{\rm H}\rangle\,[{\rm cm}^{-3}],\
 \Delta x\,[{\rm pc}]$
& $(0.1,\,6),\ (1,\,3),\ (10,\,1)$\\
$Z/Z_\odot$
& $0,\ 10^{-3},\ 10^{-2},\ 10^{-1},\ 1$\\
$\Delta t_{\rm SN}\,[{\rm Myr}]$
& $0.01,\ 0.033,\ 0.067,\ 0.1,\ 0.33,\ 0.67,\ 1$\\
\hline
\end{tabular}
\end{table}
To estimate the shell-formation time and the physical quantities at shell formation for multiple supernovae, we approximate the repeated supernova energy injection as a continuous process. The injection power can be written as $E_{\rm SN}/\Delta t_{\rm SN}$, and the total energy injected by time $t$ is $E_{\rm SN}t/\Delta t_{\rm SN}$. Replacing $E_{\rm SN}$ by $E_{\rm SN}t_{\rm sf}/\Delta t_{\rm SN}$ in the fitting relation of Eq.~(\ref{eq:singleSN_tsf}) and solving it for $t_{\rm sf}$ gives
\begin{align}
t_{\rm sf}
&=
0.047\,{\rm Myr}\,
E_{\rm 51}^{0.26}
\Delta t_{\rm 0}^{-0.26}
n_{\rm 0}^{-0.68}
\Lambda_{6,-22}^{-0.42}.
\label{eq:multiSN_tsf}
\end{align}
Substituting $E_{\rm SN}t_{\rm sf}/\Delta t_{\rm SN}$ together with this expression back into the corresponding single-SN fitting relations (Eqs.~(\ref{eq:singleSN_rsf}),~(\ref{eq:singleSN_mhotsf}), and~(\ref{eq:singleSN_psf})) yields the shell-formation quantities
\begin{align}
R_{\rm sf}
&=
19.3\,{\rm pc}\,
E_{\rm 51}^{0.33}
\Delta t_{\rm 0}^{-0.33}
n_{\rm 0}^{-0.59}
\Lambda_{6,-22}^{-0.24},
\label{eq:multiSN_rsf}
\\
M_{\rm hot,sf}
&=
145\,M_\odot\,
E_{\rm 51}^{0.97}
\Delta t_{\rm 0}^{-0.97}
n_{\rm 0}^{-0.69}
\Lambda_{6,-22}^{-0.68},
\label{eq:multiSN_mhotsf}
\\
p_{\rm sf}
&=
1.29\times10^{4}\,M_\odot\,{\rm km\,s^{-1}}\notag\\
&\times E_{\rm 51}^{1.13}
\Delta t_{\rm 0}^{-1.13}
n_{\rm 0}^{-0.74}
\Lambda_{6,-22}^{-0.60}.
\label{eq:multiSN_psf}
\end{align}
Here $\Delta t_{\rm 0}=\Delta t_{\rm SN}/{(1\,{\rm Myr})}$. 

\begin{figure*}
    \centering
    \includegraphics[width=0.8\textwidth, height=0.6\textheight, keepaspectratio]{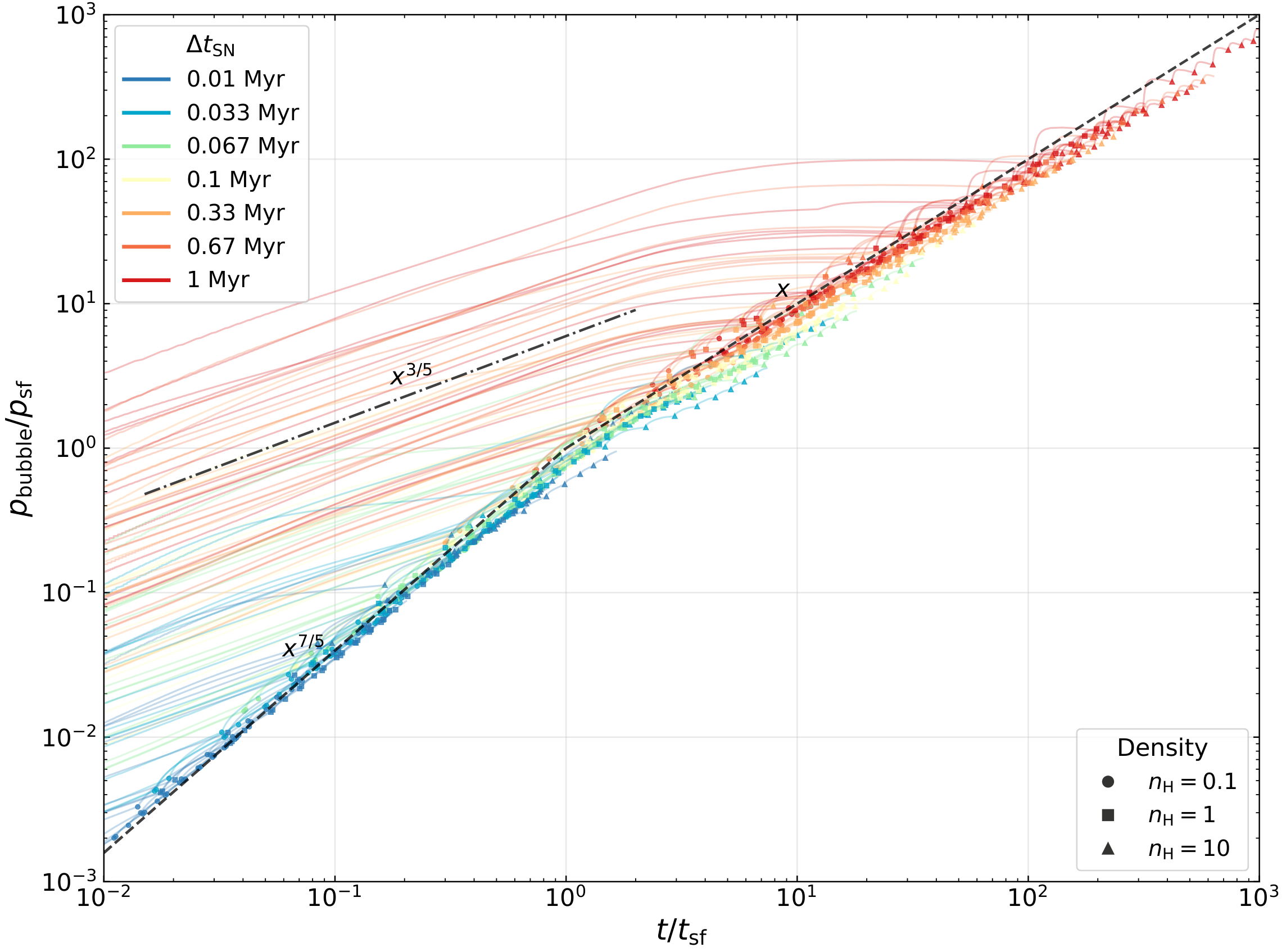}
    \caption{Radial momentum of the superbubbles in the two-phase ISM as a function of time. The momentum and time are normalized by their values at the shell formation, given in Equations~(\ref{eq:multiSN_psf}) and~(\ref{eq:multiSN_tsf}), respectively. Line colors indicate the time interval between successive supernovae as shown in the legend. Circle, square, and triangle symbols denote the models with $\langle n_{\rm H}\rangle = 0.1, 1$, and $10\,{\rm cm}^{-3}$, respectively. Each marker indicates the value at the times of individual supernova events. The black dashed lines show Equations~(\ref{eq:p_evoST_Phase_theory}),~(\ref{eq:multi_p_evo_ST}) and~(\ref{eq:multi_p_evo_MDM}).}
    \label{p_bubble_normalized}
\end{figure*}

Figure~\ref{p_bubble_normalized} shows the radial-momentum evolution of the superbubbles, with momentum and time normalized by the shell-formation values given in Equations~(\ref{eq:multiSN_psf}) and~(\ref{eq:multiSN_tsf}), respectively. The black dashed lines show the analytic scalings in Equations~(\ref{eq:p_evoST_Phase_theory}), (\ref{eq:multi_p_evo_ST}), and~(\ref{eq:multi_p_evo_MDM}); markers indicate individual supernova events. Before the second explosion, the momentum evolves as that of a single remnant, with $p\propto t^{3/5}$ during its pre-shell-formation stage. With repeated explosions, the pre-shell-formation evolution broadly follows the Weaver solution $p\propto t^{7/5}$ \citep{Weaver1977}. At late times after shell formation, the momentum evolution is well described by the momentum-driven model $p\propto t$ (See Appendix~\ref{sec:analytic_theory}).

After shell formation, the momentum evolutions show run-dependent deviation from the ideal momentum-driven prediction \citep{Avedisova1972}. In a single-phase isothermal ISM, such deviation has been interpreted as two discrete branches produced by different degrees of continuity in the energy injection \citep{Oku2022}. In our two-phase ISM simulations, however, the magnitude of the deviation varies continuously across runs, and a threshold of the form $\Delta t_{\rm SN}<a\,t_{\rm PDS}$ cannot cleanly separate the curves into two distinct evolutionary branches.

\begin{figure}
    \centering
    \includegraphics[width=1\linewidth]{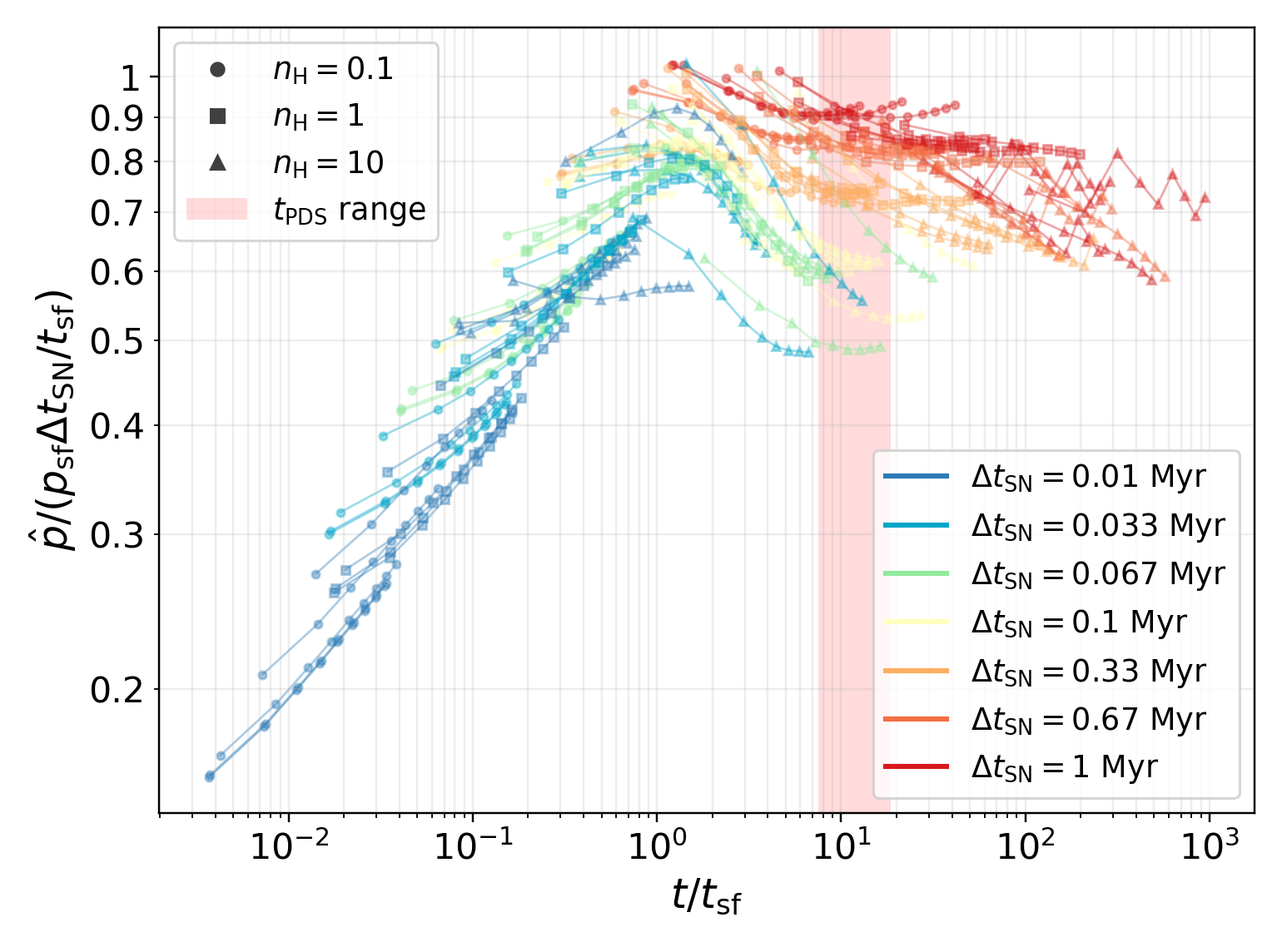}
    \caption{Averaged contribution of individual supernovae to the radial momentum of the superbubbles, $\hat{p}$, as a function of $t/t_{\rm sf}$. The momentum is normalized by $p_{\rm sf}\Delta t_{\rm SN}/t_{\rm sf}$. The red shaded region shows the range of the $t_{\rm PDS}$ across the explored parameter space.}
    \label{p_hat_normalized}
\end{figure}

To quantify the radial momentum contributed by individual supernovae, we take the last momentum measurement before the $(N+1)$-th supernova injection and divide it by the number of supernovae already injected, $N$. We define the resulting quantity, $\hat{p}$, as the mean contribution of the first $N$ supernovae to the radial momentum of the superbubble. 
Figure~\ref{p_hat_normalized} shows the time evolution of $\hat{p}$.

In the idealized momentum-driven model, the time evolution of the momentum of a superbubble is expected to follow $(p_{\rm bubble}/p_{\rm sf})=(t/t_{\rm sf})$, and each supernova occurring after shell formation contributes the radial momentum by $p_{\rm sf}\Delta t_{\rm SN}/t_{\rm sf}$ (see Appendix~\ref{sec:analytic_theory}). We therefore normalize $\hat{p}$ by this quantity. Because $t_{\rm PDS}$ and $t_{\rm sf}$ have similar parameter dependences, $t_{\rm PDS}\approx10\,t_{\rm sf}$ for all simulations, and all cases fall within the red band. After shell formation, $\hat{p}$ decreases before approaching a nearly steady value after $t_{\rm PDS}$. This decline temporarily causes the total superbubble momentum to grow more slowly than $p\propto t$. Once $\hat{p}$ becomes approximately steady, successive supernovae contribute momentum at a nearly constant rate, and the superbubble approaches the momentum-driven scaling $p\propto t$. Differences in the magnitude of the decline and the asymptotic value of $\hat{p}$ therefore account for the differences among the post-shell-formation momentum curves.

\begin{figure*}
    \centering
    \includegraphics[width=\textwidth, height=0.6\textheight, keepaspectratio]{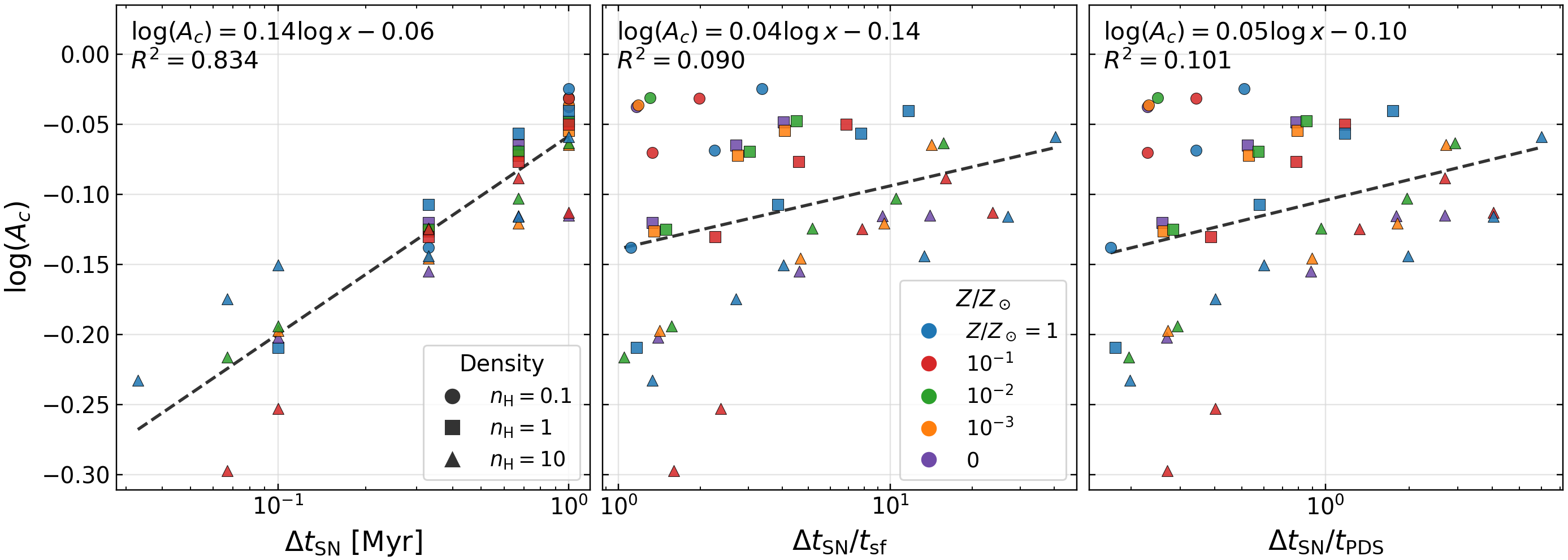}
    \caption{Correlation of the radial-momentum scaling factor $A_{\rm c}$ (Equation~(\ref{eq:Ac_definition})) as a function of the supernova injection interval $\Delta t_{\rm SN}$ and measures of energy-injection continuity $\Delta t_{\rm SN}/t_{\rm PDS}$ and $\Delta t_{\rm SN}/t_{\rm sf}$. Blue, red, green, orange, and purple markers denote the models with $Z/Z_{\odot}=1, 10^{-1}, 10^{-2}, 10^{-3}$, and $0$, respectively, while circle, square, and triangle symbols denote the models with $\langle n_{\rm H} \rangle=0.1, 1$, and $10\,{\rm cm}^{-3}$, respectively. The black dashed line in each panel shows the best-fit linear relation, and the corresponding functional form and correlation coefficient are given in the panel. }
    \label{Ac_plot}
\end{figure*}

To quantify the run-dependent deviations, we fit the late-time radial momentum of each simulation separately at $t>10t_{\rm sf}$ using 
\begin{equation}
\frac{p_{\rm bubble}}{p_{\rm sf}}=A_{\rm c}\frac{t}{t_{\rm sf}},
\label{eq:Ac_definition}
\end{equation}
where $A_{\rm c}$ is a dimensionless coefficient that measures the normalized rate of radial-momentum growth during the momentum-driven stage. 

\begin{figure*}
    \centering
    \includegraphics[width=0.7\textwidth, height=0.6\textheight, keepaspectratio]{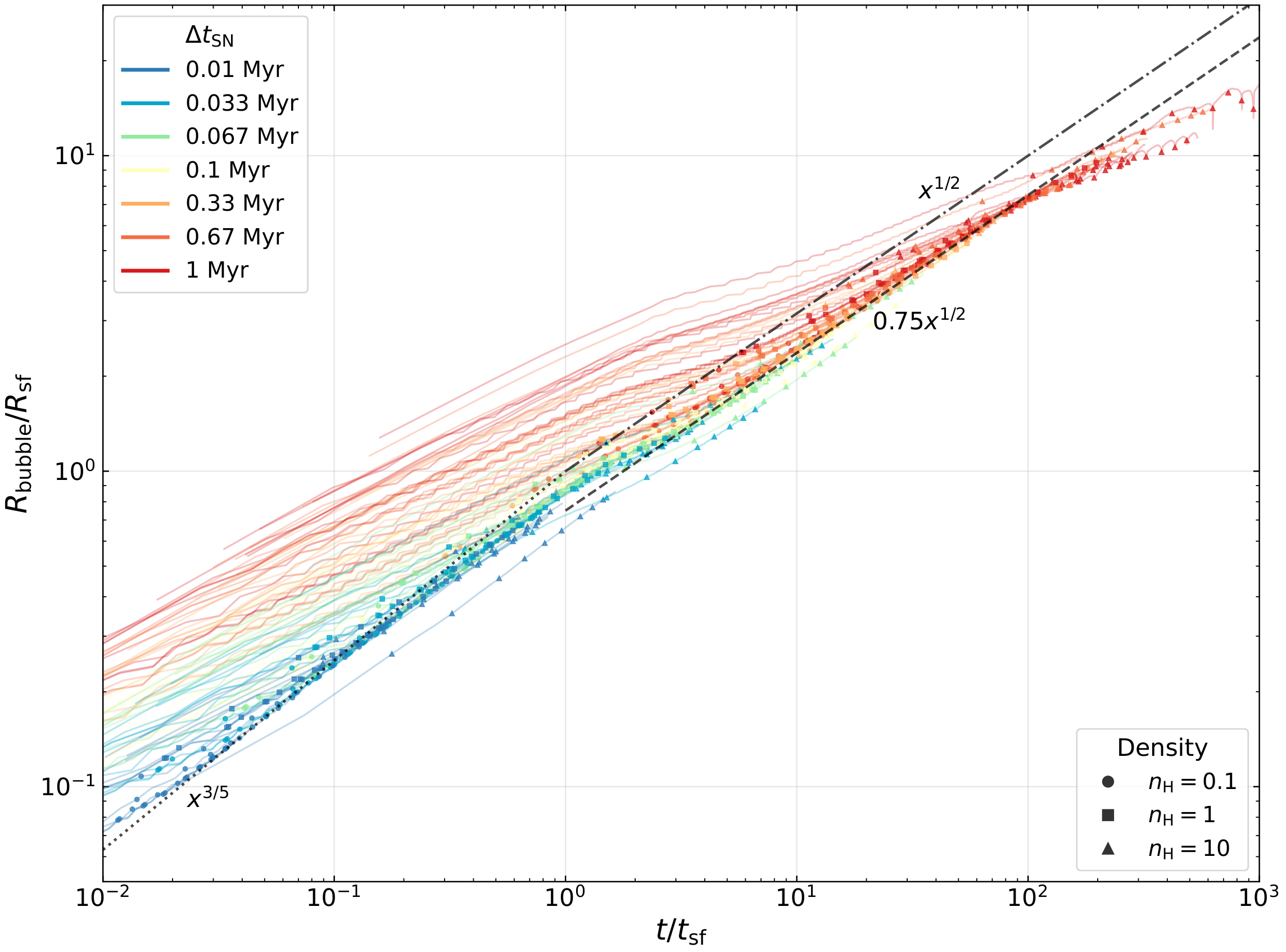}
    \caption{Radius of the superbubbles in the two-phase ISM as a function of time. The radius and time are normalized by their values at the shell-formation, given in Equations~(\ref{eq:multiSN_rsf}) and (\ref{eq:multiSN_tsf}). Line colors indicate the time interval between successive supernovae as shown in the legend. Circle, square, and triangle symbols denote the models with $\langle n_{\rm H}\rangle = 0.1, 1$, and $10\,{\rm cm}^{-3}$, respectively. Each marker indicates the value at the times of individual supernova events.
    The black dotted, dash-dotted, and dashed lines show Equations~(\ref{eq:multi_r_evo_ST}),~(\ref{eq:multi_r_evo_MDM}), and the power-law fit $\frac{R_{\rm bubble}}{R_{\rm sf}}
=0.75\left(\frac{t}{t_{\rm sf}}\right)^{1/2}$, respectively.}
    \label{R_bubble_normalized}
\end{figure*}

Figure~\ref{Ac_plot} compares $A_{\rm c}$ with the absolute supernova interval $\Delta t_{\rm SN}$ and its ratios to the pressure-driven snowplow timescale and the shell-formation time, $\Delta t_{\rm SN}/t_{\rm PDS}$ and $\Delta t_{\rm SN}/t_{\rm sf}$, respectively. These ratios have been used in previous studies to distinguish between continuous and discrete energy-injection regimes \citep{Kim2017,Oku2022}. We find that $A_{\rm c}$ correlates most clearly with the absolute interval, whereas no clear universal correlation is found with either time-scale ratio. This positive dependence on $\Delta t_{\rm SN}$ is consistent with \citet{Kim2017}, who similarly found that the late-time radial momentum contributed per supernova increases with the interval between explosions. Shorter intervals yield smaller values of $A_{\rm c}$ and lower asymptotic momentum contributions per supernova; in the shortest-interval runs, the latter is approximately $50\%$ of the value predicted by Equation~(\ref{eq:multi_p_evo_MDM}). A power-law fit gives
\begin{align}
A_{\rm c}=0.87\,\Delta t_{\rm 0}^{0.14}.
\end{align}
Therefore, the radial-momentum evolution of the superbubble can be described by the following piecewise function:
\begin{align}
\frac{p_{\rm bubble}}{p_{\rm sf}}
=
\begin{cases}
\left(\dfrac{t}{t_{\rm sf}}\right)^{7/5}, & t \le t_{\rm sf}, \\[6pt]
0.87\,\Delta t_{\rm 0}^{0.14}\dfrac{t}{t_{\rm sf}}, & t > t_{\rm sf}.
\end{cases}
\label{eq:multi-sn-momentum-fit}
\end{align}
For the same reason, the growth of the superbubble radius also slows briefly after shell formation. Compared with the momentum evolution, however, the radius evolution is more convergent among different runs. Figure~\ref{R_bubble_normalized} shows the normalized radius as a function of normalized time, using Equations~(\ref{eq:multiSN_rsf}) and (\ref{eq:multiSN_tsf}) for the normalization.

Similarly, before shell formation, the radius follows the Weaver solution, $r\propto t^{3/5}$. After shell formation, the radius undergoes a short phase of slower growth and then approaches the momentum-driven scaling $r\propto t^{1/2}$. We fit the radius evolution with the following piecewise function.
\begin{align}
\frac{R_{\rm bubble}}{R_{\rm sf}}
=
\begin{cases}
\left(\dfrac{t}{t_{\rm sf}}\right)^{3/5}, & t \le t_{\rm sf}, \\[6pt]
0.75\left(\dfrac{t}{t_{\rm sf}}\right)^{1/2}, & t_{\rm sf}<t.
\end{cases}
\label{eq:multi-sn-radius-fit}
\end{align}
Notably, when $\Delta t_{\rm SN}\gg t_{\rm sf}$ (for example, $\Delta t_{\rm SN}=1~{\rm Myr}$ and $n_{\rm H}=10~{\rm cm}^{-3}$, for which $\Delta t_{\rm SN}/t_{\rm sf}>10$), the radius evolution departs from the continuous-energy-injection approximation and instead exhibits characteristics of an isolated supernova remnant, asymptotically approaching $R\propto t^{2/7}$. The radius fit above may therefore not apply in the regime $\Delta t_{\rm SN}\gg t_{\rm sf}$. Nevertheless, even for the most extreme parameter combinations considered here, the radial-momentum evolution shows no clear departure from the continuous-energy-injection approximation. Still more extreme cases, such as $\Delta t_{\rm SN}/t_{\rm sf}>100$, lie beyond the scope of this study.

\citet{Lancaster2021} studied the fractal properties of the shell--bubble interface using a continuous-energy-injection model. They found that the higher turbulent levels in models with stronger energy injection promote more efficient interface mixing, so that more luminous winds exhibit smaller momentum boosts. This behavior is similar to the trend discussed in the previous section, in which $\hat{p}$ decreases as $\Delta t_{\rm SN}$ decreases. To test this interpretation, we compute the energy-loss rate caused by radiative cooling at the shell--bubble interface after shell formation as shown in Figure~\ref{Interface_cooling}.

\onecolumngrid

\vbox{%
    {\centering
     \includegraphics[width=0.8\textwidth]{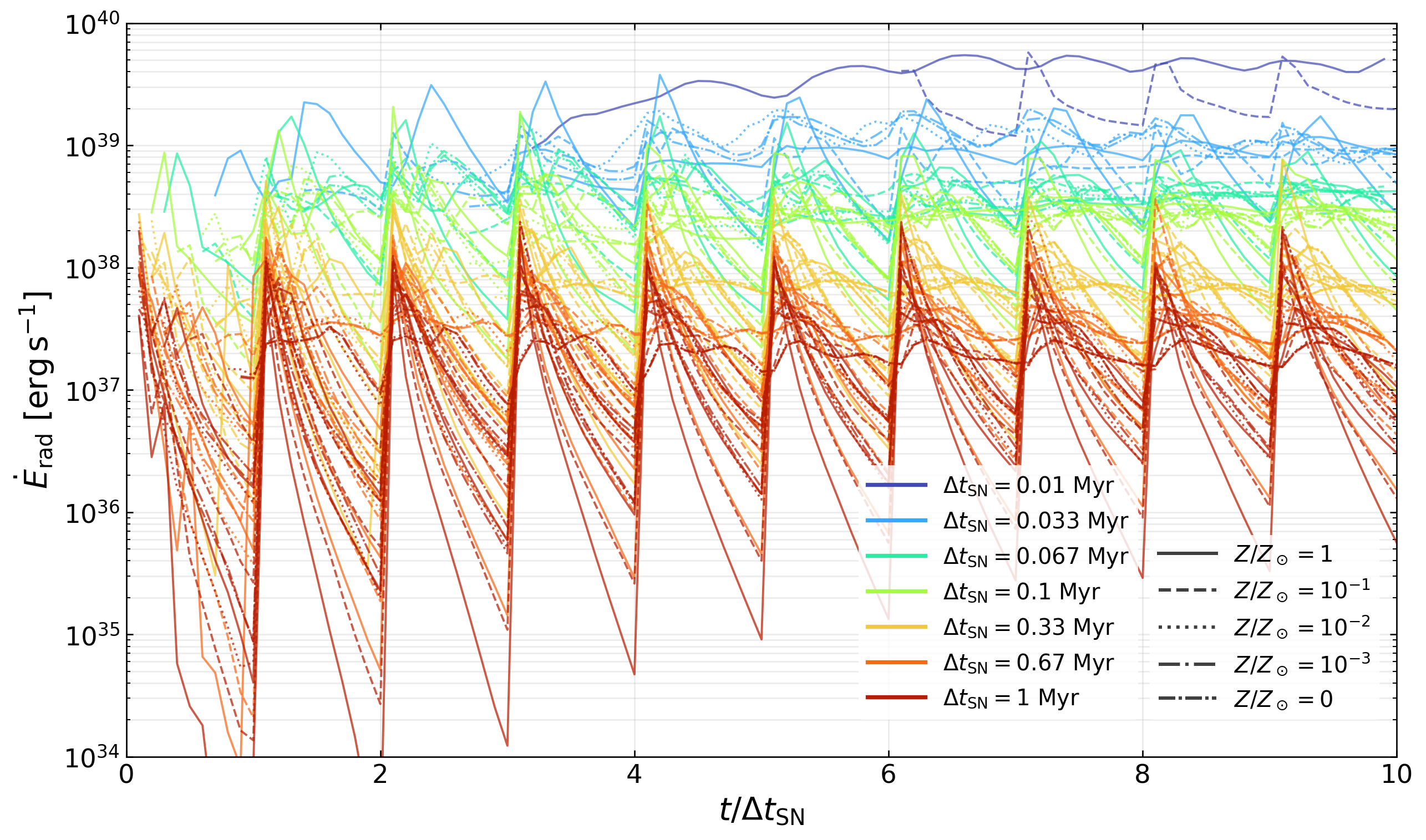}\par}%
    \figcaption{\small Energy-loss rate due to radiative cooling at the shell--bubble interface after shell formation as a function of time. The time on the horizontal axis is normalized by the supernova time interval $\Delta t_{\rm SN}$. Line colors and line styles indicate $\Delta t_{\rm SN}$ and $Z$, respectively, as shown in the legend. We include one layer of cells on each side of the interface in the statistics. \label{Interface_cooling}}%
}
\medskip
\twocolumngrid

\begin{figure*}[p]
    \centering
    \begin{minipage}[c]{0.84\textwidth}
        \centering
        \includegraphics[
            width=\linewidth,
            height=\textheight,
            keepaspectratio
        ]{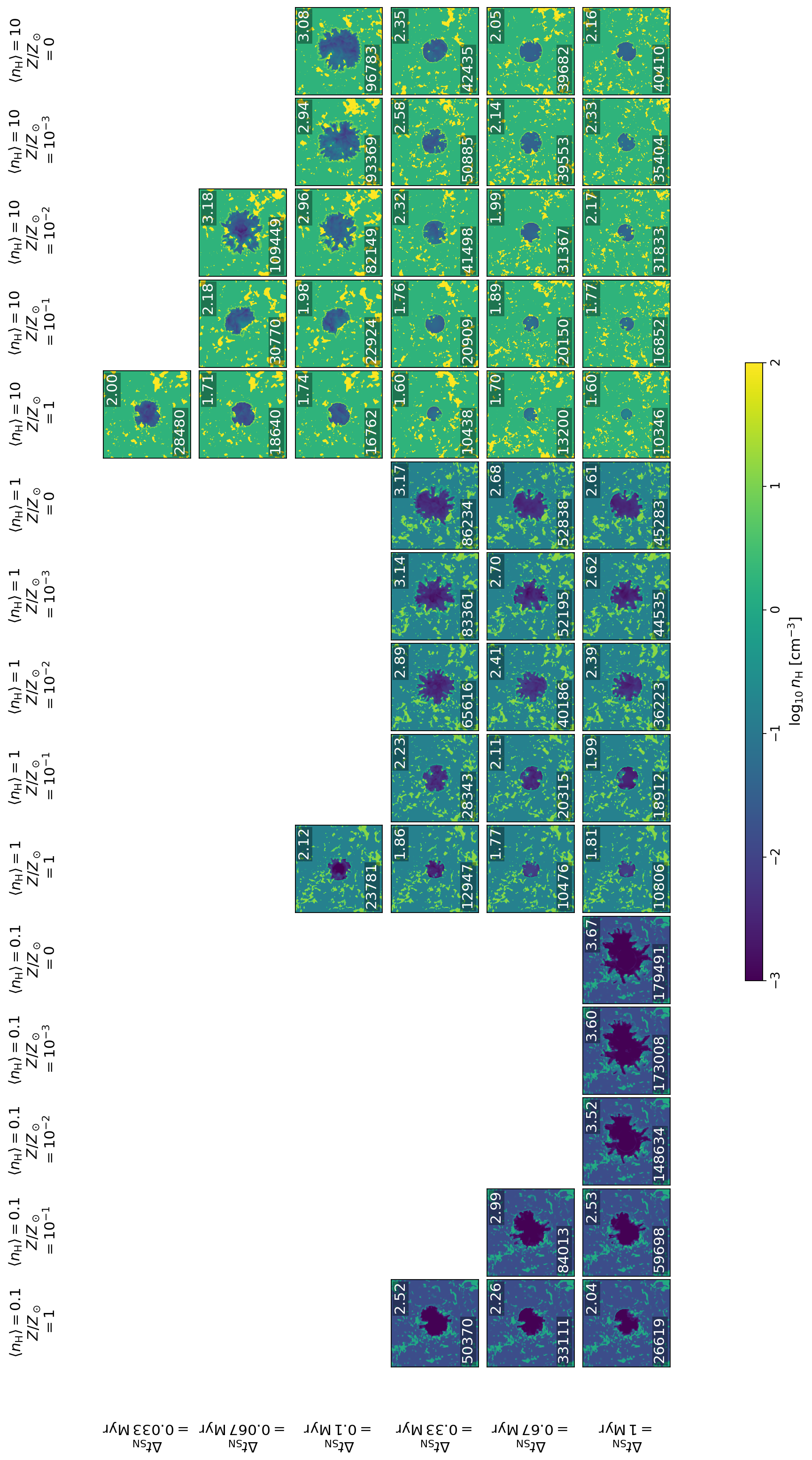}
    \end{minipage}%
    \hfill
    \begin{minipage}[c]{0.13\textwidth}
        \centering
        \rotatebox{90}{%
            \parbox{0.70\textheight}{%
                \caption{Density slices through the box center at $t=10t_{\rm sf}$. The numbers in the lower-left and upper-right corners of each panel indicate the number of grid faces that are identified as interface and the interface area normalized by $4\pi R_{\rm bubble}^2$, respectively. The blank regions indicate cases in which the simulations ended before the system evolved to $t = 10 t_{\rm sf}$.}
                \label{slice_10tsf}
            }%
        }
    \end{minipage}
\end{figure*}

We also examined density slices at three representative times, $t_{\rm sf}$, $5t_{\rm sf}$, and $10t_{\rm sf}$, to compare superbubble morphology across different supernova injection intervals. For brevity, only the slices at $t=10t_{\rm sf}$ are shown in Figure~\ref{slice_10tsf}. The numbers in the lower-left and upper-right corners of each panel give the number of shell--bubble interfaces and the interface area normalized by $4\pi R_{\rm bubble}^2$, respectively.

Although we do not perform a rigorous calculation of the fractal dimension, higher energy-injection rates produce a more fragmented shell--bubble interface and a larger interface area, which most directly promotes stronger mixing at the interface and thereby increases cooling efficiency there.

As shown in Figure~\ref{Interface_cooling}, the strongest cooling peaks occur immediately after supernova events. The interface cooling rate can differ by more than an order of magnitude between the simulations with the highest and lowest energy-injection rates. Previous simulation studies have shown that mixing and cooling at the interface play a key role in setting the momentum injected by supernovae \citep{Fierlinger2016,ElBadry2019,Lancaster2021}. In simulations with stronger interface cooling, both the per-supernova momentum $\hat{p}$ and the overall radial momentum of the superbubble decrease. This provides a natural explanation for the deviation in momentum evolution among different models after shell formation. We suggest that when a supernova explodes inside a superbubble after shell formation, the blast wave does not have enough time to cool before reaching the superbubble shell because the hot interior is more diffuse and hotter than the undisturbed ambient medium. Thus, when the individual supernova blast wave reaches the shell, it is still in the ST stage, during which thermal energy is converted into radial momentum. Upon encountering the shell, the shocked gas rapidly cools through interface mixing and radiative energy losses, and transfers momentum to the superbubble shell. In simulations with more efficient interface cooling, radiative losses remove more energy before it can be converted into momentum, causing the late-time momentum growth of the superbubble to fall further below the analytic prediction of \citet{Avedisova1972}.

\subsection{Convergence with Random Injection Radius}
\label{sec:random_center}

In the previous sections, we repeatedly injected energy at the box center to model successive supernova events in a star cluster. In real star clusters, however, supernova events occur at different positions. In this section, we randomize the energy-injection centers and study how the superbubble dynamics depend on the random injection radius, which represents the size of the star cluster.

We first assume that supernova events are uniformly distributed inside the star cluster. We define a random injection radius $R_{\rm rand}$ and randomly select positions inside a sphere of this radius centered on the box center as the supernova locations. The probability of a supernova event is the same for equal-volume elements inside the sphere. Therefore, the mean pairwise distance between supernova events is \(\langle d\rangle=\frac{36}{35}R_{\rm rand}\), and the standard deviation is \(\sigma_d=\sqrt{\langle d^2\rangle-\langle d\rangle^2}=\frac{\sqrt{174}}{35}R_{\rm rand}\). To make the simulations more representative and avoid extreme spatial configurations, we require both the mean and median of the pairwise distances to lie within \(\langle d\rangle\pm\frac{1}{2}\sigma_d\).

We perform simulations for the parameter combinations listed in Table~\ref{Rrand_run_par}. All simulations adopt a two-phase, approximately isobaric ISM with thermal conduction enabled; physical parameters not specified in the table are identical to those described in Section~\ref{sec:method}.

\begin{table}
\centering
\caption{Parameter grid for the random injection radius simulations. $\langle n_{\rm H}\rangle$ is the mean hydrogen number density of the ISM; $Z/Z_\odot$ is the metallicity relative to solar; $\Delta t_{\rm SN}$ is the time interval between successive
supernovae; and $R_{\rm rand}$ is the random injection radius within which supernova positions are sampled uniformly. The pairs specify the density--metallicity combinations. Spatial resolutions are assigned according to the mean ISM density, as listed in Table~\ref{MultiSN_run_par}.}
\label{Rrand_run_par}
\small
\begin{tabular}{@{}ll@{}}
\hline
\hline
Parameter & Value\\
\hline
$\langle n_{\rm H}\rangle\,[{\rm cm}^{-3}],\ Z/Z_\odot$
& $(0.1,\,1),\ (1,\,1),\ (1,\,10^{-2})$\\
$\Delta t_{\rm SN}\,[{\rm Myr}]$
& $0.01,\ 0.1,\ 1$\\
$R_{\rm rand}\,[{\rm pc}]$
& $0,\ 1,\ 10,\ 20,\ 30,\ 50,\ 70,\ 90,\ 120$\\
\hline
\end{tabular}
\end{table}

Because we seek to determine whether spatially randomizing the injection sites enhances or suppresses supernova feedback, we aim to identify a general description of superbubble radial momentum evolution as a function of $R_{\rm rand}$.

\begin{figure*}
    \centering
    \includegraphics[width=1\textwidth, height=1\textheight, keepaspectratio]{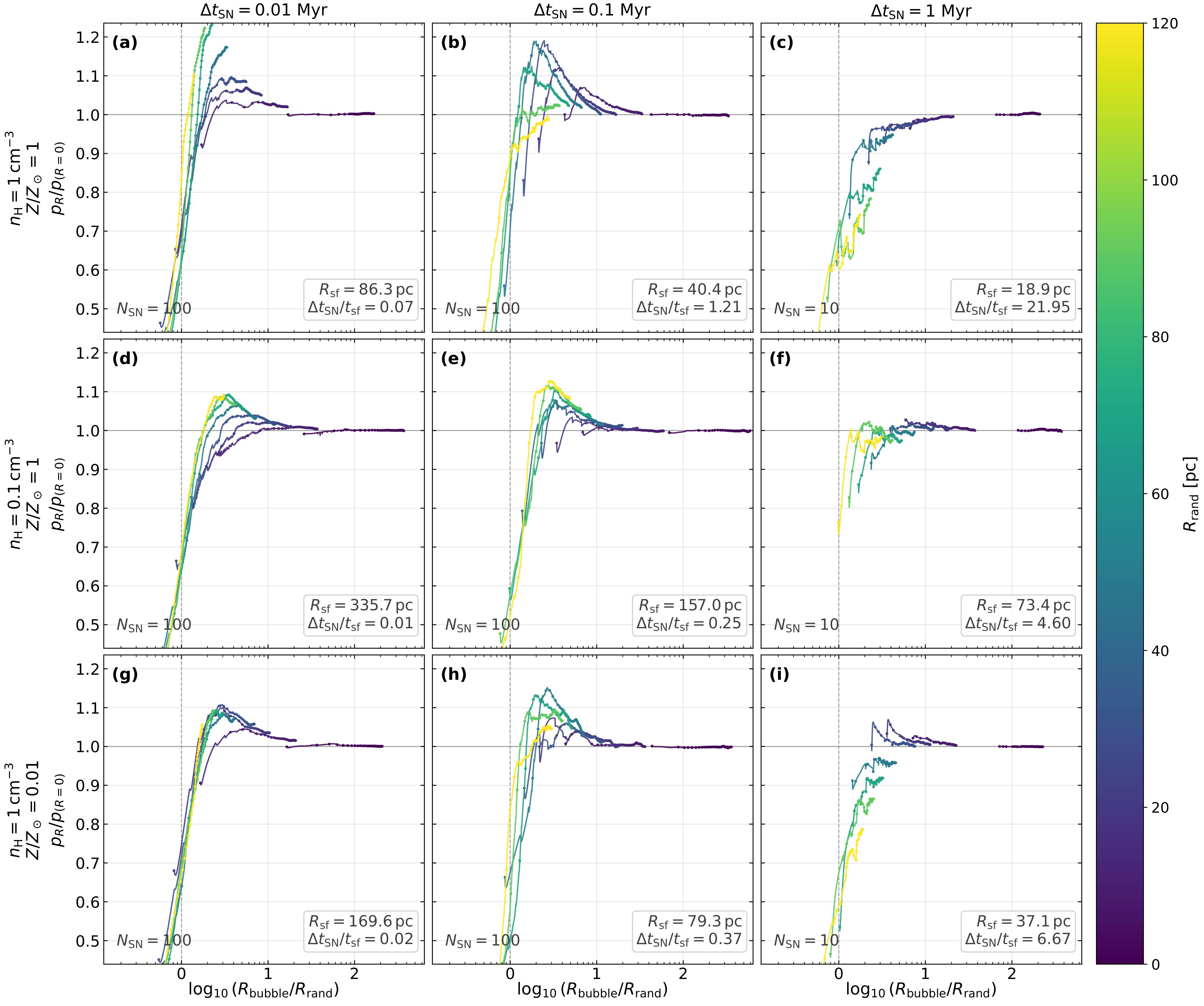}
    \caption{Normalized radial momentum of superbubbles driven by spatially distributed supernovae in a two-phase ISM, plotted as a function of $R_{\rm bubble}(t)/R_{\rm rand}$. Momentum is normalized by $p(R=0)$, the radial momentum with all supernovae injected at the box center. Panels~(a)--(c) show simulations with $\langle n_{\rm H} \rangle=1~{\rm cm}^{-3}$ and $Z/Z_\odot=1$; panels~(d)--(f) show simulations with $\langle n_{\rm H} \rangle=0.1~{\rm cm}^{-3}$ and $Z/Z_\odot=1$; and panels~(g)--(i) show simulations with $\langle n_{\rm H} \rangle=1~{\rm cm}^{-3}$ and $Z/Z_\odot=10^{-2}$. The annotations give the number of supernovae $N_{\rm SN}$, the shell-formation radius $R_{\rm sf}$, and the time-scale ratio $\Delta t_{\rm SN}/t_{\rm sf}$.}
    \label{Rrand_p_normalized}
\end{figure*}

Figure~\ref{Rrand_p_normalized} shows the normalized radial momentum as a function of $R_{\rm bubble}(t)/R_{\rm rand}$. We normalize the momentum by that of the corresponding run with $R_{\rm rand}=0$, denoted by $p(R_{\rm rand}=0)$ and abbreviated as $p(R=0)$ below and in the figure. We calculate $R_{\rm bubble}(t)$ using Equation~(\ref{eq:multi-sn-radius-fit}), supplemented by $({R_{\rm bubble}}/{R_{\rm sf}})=({t}/{t_{\rm sf}})^{0.29}$ for $t_{\rm sf}<t\le4t_{\rm sf}$ to ensure a smooth transition between the branches of the piecewise relation.

To obtain adequate temporal coverage, we increase the number of supernova events in the runs with $\Delta t_{\rm SN}=0.01~{\rm Myr}$ and $0.1~{\rm Myr}$ and evolve them for correspondingly longer times. For the runs with $R_{\rm rand}=0~{\rm pc}$, the results can be compared directly with the fitting relations in Equations~(\ref{eq:multi-sn-momentum-fit}) and~(\ref{eq:multi-sn-radius-fit}). We find that, even when the number of supernovae is increased to 100, both the radial momentum and radius evolution remain well described by these relations.

We find that the radial momentum of the superbubbles approximately converges to $p(R=0)$ once $R_{\rm bubble}(t)/R_{\rm rand}\gtrsim10$, that is, when the bubble radius greatly exceeds the size of the star cluster. At $R_{\rm bubble}(t)/R_{\rm rand}<10$, spatially random injection either enhances or suppresses the radial momentum to varying degrees, with the magnitude of the effect depending on both $\Delta t_{\rm SN}$ and $R_{\rm rand}$. At early times, the momentum enhancement increases with $R_{\rm rand}$ when $R_{\rm rand}<1.5R_{\rm sf}$, whereas it decreases with increasing $R_{\rm rand}$ once $R_{\rm rand}>1.5R_{\rm sf}$. Clarifying the physical mechanism underlying this behavior requires further investigation and lies beyond the scope of this study.

We caution that the radial momentum is always calculated relative to the box center. At early times, before the individual remnants merge into a coherent superbubble, an off-center supernova expands approximately radially with respect to its own explosion site rather than the box center. Projecting its momentum onto radial directions defined relative to the box center therefore underestimates the radial momentum of the individual remnant. This geometrical bias produces the apparent momentum suppression at $R_{\rm bubble}(t)/R_{\rm rand}<2$ and should not be interpreted as a physical effect.

The results above allow us to derive a criterion under which the radial momentum of a superbubble in a realistic star cluster or stellar association converges to $p(R=0)$. We assume $E_{\rm 51}=1$, that supernovae occur uniformly over a period of $12~{\rm Myr}$, that the cluster radius is $R_{\rm rand}$, and that the total number of supernovae is $N_{\rm SN}$. We then obtain
\begin{align}
R_{\rm bubble}(t)&=\frac{R_{\rm bubble}}{t}\Delta t_{\rm SN}N_{\rm SN}\notag\\
&=66\,{\rm pc}~t_{\rm 0}^{-0.5}
N_{\rm SN}
\Delta t_{\rm 0}^{0.80}
n_{\rm 0}^{-0.25}
\Lambda_{6,-22}^{-0.025},\\
R_{\rm bubble}(t)&>10\,R_{\rm rand}.
\end{align}
where $t_{\rm 0}=t/(1\,{\rm Myr})=12$ and $\Delta t_{\rm 0}=12/N_\mathrm{SN}$. Because $R_{\rm bubble}(t)$ depends only weakly on $\Lambda_{6,-22}$, we neglect this dependence and obtain the condition
\begin{align}
N_{\rm SN}>
1.9\times10^{-6}
\left(\frac{R_{\rm rand}}{1~{\rm pc}}\right)^5
n_0^{1.25},
\label{eq:Rrand_condition}
\end{align}
under which the radial momentum of a superbubble converges to $p(R=0)$.
Because $N_{\rm SN}\geq1$, the radial momentum converges to $p(R=0)$ for any number of supernovae if the cluster size satisfies $1.9\times10^{-6}
\left(\frac{R_{\rm rand}}{1~{\rm pc}}\right)^5n_{\rm 0}^{1.25}<1$, or equivalently $
\left(\frac{R_{\rm rand}}{1~{\rm pc}}\right) n_{\rm 0}^{0.25}<14$. The typical range of ambient density is approximately $0.1~{\rm cm}^{-3}\lesssim n_{\rm H}\lesssim100~{\rm cm}^{-3}$, so this condition is generally satisfied for clusters with radii below $5~{\rm pc}$. For more extended OB associations, however, the effects of the spatial distribution of supernovae on superbubble momentum evolution require more careful consideration.

\subsection{Supernovae in Star Clusters}\label{sec:feedback_model}

In this section, we first estimate the radial momentum and radius of a superbubble produced by an individual star cluster or stellar association. Following \citet{Oku2022}, we then construct a supernova momentum-feedback model for isolated-galaxy and cosmological simulations.

We assume that the duration of supernova activity in a star cluster is sufficiently long for the superbubble to enter the steady momentum-driven stage, and that the relation between cluster size and the number of supernovae satisfies Equation~(\ref{eq:Rrand_condition}).

For a superbubble driven by an individual star cluster, the momentum and radius contributions per supernova can be obtained directly from Equations~(\ref{eq:multi-sn-momentum-fit}) and~(\ref{eq:multi-sn-radius-fit}):
\begin{align}
\hat{p}&=\frac{p_{\rm bubble}}{t}\Delta t_{\rm SN}\notag\\
&=2.4\times10^{5}\,M_\odot\,{\rm km\,s^{-1}}\,
E_{\rm 51}^{0.87}
\Delta t_{\rm 0}^{0.27}
n_{\rm 0}^{-0.057}
\Lambda_{6,-22}^{-0.17},\\
\hat{R}&=\frac{R_{\rm bubble}}{t}\Delta t_{\rm SN}\notag\\
&=66\,{\rm pc}\,\times t_{\rm 0}^{-0.5}
E_{\rm 51}^{0.20}
\Delta t_{\rm 0}^{0.80}
n_{\rm 0}^{-0.25}
\Lambda_{6,-22}^{-0.025}.
\end{align}
Thus, for a star cluster or stellar association containing $N_{\rm SN}$ supernovae, the total radial momentum and radius of the resulting superbubble are
\begin{align}
p_{\rm cluster}&=2.4\times10^{5}\,M_\odot\,{\rm km\,s^{-1}}\notag\\
&\times N_{\rm SN}
E_{\rm 51}^{0.87}
\Delta t_{\rm 0}^{0.27}
n_{\rm 0}^{-0.057}
\Lambda_{6,-22}^{-0.17},\\
R_{\rm cluster}&=66\,{\rm pc}\notag\\
&\times t_{\rm 0}^{-0.5}
N_{\rm SN}
E_{\rm 51}^{0.20}
\Delta t_{\rm 0}^{0.80}
n_{\rm 0}^{-0.25}
\Lambda_{6,-22}^{-0.025}.
\end{align}

In typical cosmological simulations, however, a star particle represents a large stellar population, and the mass resolution is generally insufficient to resolve individual star clusters. The equations above therefore cannot be applied directly. Following \citet{Oku2022}, we assume a power-law initial cluster mass function (ICMF), $dN/dM_{\rm c}\propto M_{\rm c}^{-2}$, where $M_{\rm c}$ is the stellar cluster mass. For a fixed stellar initial mass function (IMF), the number of supernovae is proportional to the cluster mass, giving $dN/dN_{\rm SN}\propto N_{\rm SN}^{-2}$, where $N_\mathrm{SN}$ is the number of supernova events in a star cluster. We average Equations~(\ref{eq:multi-sn-momentum-fit}) and~(\ref{eq:multi-sn-radius-fit}) over this distribution to obtain the mean momentum and effective radius per supernova for an unresolved stellar population:
\begin{align}
    \hat{p} &= \int_{N_{\rm SN, min}}^{N_{\rm SN, max}} p_{\rm bubble}(t=T_{\rm SN})\, \frac{dN}{dN_\mathrm{SN}}\,dN_\mathrm{SN},\\
    \hat{R} &= \left[\int_{N_{\rm SN, min}}^{N_{\rm SN, max}} R_{\rm bubble}(t=T_{\rm SN})^3\,\frac{dN}{dN_\mathrm{SN}}\,dN_\mathrm{SN}\right]^{1/3}.
\end{align}
We adopt $E_{\rm 51}=1$; $(N_{\rm SN,min},N_{\rm SN,max})=(1,500)$ and $\frac{dN}{dN_\mathrm{SN}}=\frac{1}{\ln500}N_\mathrm{SN}^{-2}$. Here $T_{\rm SN}=t_\mathrm{SN,end}-t_\mathrm{SN,start}\sim12\,{\rm Myr}$ is the supernova duration. Therefore, $\Delta t_\mathrm{SN}=12/N_\mathrm{SN}~{\rm Myr}$, and we obtain
\begin{align}
\hat{p}&=2.4\times10^{5}\,M_\odot\,{\rm km\,s^{-1}}
\,n_{\rm 0}^{-0.057}
\,\Lambda_{6,-22}^{-0.17},\\
\hat{R}&=100\,{\rm pc}
\,n_{\rm 0}^{-0.25}
\,\Lambda_{6,-22}^{-0.025}.
\end{align}
For a star particle representing $\mathcal{N}_{\rm SN}$ supernovae, the radial momentum injected into the ISM and the effective injection radius are
\begin{align}
p_{\rm particle}&=
\mathcal{N}_{\rm SN}\
\hat{p},\\
R_{\rm particle}&=
\mathcal{N}_{\rm SN}^{1/3}\
\hat{R}.
\end{align}
Compared with the results of \citet{Oku2022} in a single-phase isothermal ISM, our radial momentum and radius are about 36\% and 64\% larger, respectively, while their dependences on the environmental parameters remain similar.

\section{Discussion}\label{sec:discussion}

This study investigates how the multiphase structure of the interstellar medium (ISM), the temporal and spatial clustering of supernova events, and thermal conduction jointly determine the dynamical evolution of individual supernova remnants and superbubbles. In this section, we compare our results with previous studies and discuss the main results of this work, the limitations of the current simulations, and possible directions for future research.

\subsection{Comparison with Previous Works}

\citet{KimOstriker2015} studied the dynamical evolution of individual supernova remnants and found that their final momentum is typically $1.5$--$1.6$ times the shell-formation momentum, with a smaller ratio in a two-phase medium. In our simulations, this ratio is approximately $1.45$, in close agreement with their findings. They also found that the momentum evolution is insensitive to the mean density and structure of the ISM, a conclusion confirmed by our study. 

\citet{Kim2017} used three-dimensional hydrodynamic simulations to study superbubble evolution in a two-phase ISM, neglecting thermal conduction. They found that longer explosion intervals yield larger momentum contributions per supernova. We confirm and extend this result by providing a quantitative description and proposing a possible physical mechanism. They also suggested that post-shell-formation superbubble evolution is better described by a momentum-driven model \citep{Avedisova1972}, a conclusion also supported by our results.

\citet{Yadav2017} studied randomly distributed explosion sites, but focused on when supernova remnants overlap and form a persistently overpressured superbubble. In contrast, we investigate when the radial momentum of a superbubble can be approximated by the colocated-injection result. The criteria for the number of supernovae derived in the two studies therefore have different physical meanings and cannot be directly compared.

\citet{ElBadry2019} used one-dimensional hydrodynamic simulations to investigate the effects of interface mixing efficiency and explicit thermal conduction on superbubble dynamics, representing interface mixing through an effective diffusivity. Our results are consistent with their physical picture in terms of numerical convergence and the effects of thermal conduction. However, our results suggest that the parameterized mixing efficiency does not necessarily depend explicitly on the SN injection interval, and that explicit thermal conduction can still have a small effect on superbubble dynamics even in two-phase simulations with strong interface mixing.

\citet{Lancaster2021} studied the momentum evolution of superbubbles driven by continuous energy injection from stellar winds. They found that higher wind luminosities produce smaller momentum enhancement factors, a result closely consistent with the physical picture inferred from our multiple-supernova simulations. 

\citet{Lancaster2021} also emphasized the importance of turbulent interface mixing for radiative energy losses, but their stellar-wind simulations instead show higher interface fractal dimensions at lower injection luminosities. Although a strict one-to-one comparison with their results is not appropriate because we have not rigorously measured the fractal dimension across spatial scales, we offer two possible explanations for this difference that can be tested in future work. First, the energy-injection mechanisms differ: \citet{Lancaster2021} adopted continuous energy injection from stellar winds, whereas we consider discrete supernova events. This difference may affect the structure of the superbubble and the interface. Second, the criteria for selecting the measurement times differ. They measured the fractal dimension at a fixed bubble radius. In contrast, because we focus on energy losses during late-time superbubble evolution, we select measurement times according to the shell-formation time. The absolute measurement times and bubble radii therefore vary among simulations.

We adopt a physical setup very similar to that of the multiple-supernova simulations of \citet{Oku2022}, but allow the background ISM to evolve for longer before the first supernova, enabling it to develop distinct cold and warm phases. \citet{Oku2022} found a similar deviation in the late-time superbubble momentum evolution, which they interpreted as two distinct branches corresponding to continuous and discrete injection. In our simulations, however, the magnitude of the deviation varies continuously across runs and shows a clear dependence only on the absolute supernova interval, indicating that the late-time momentum evolution in a two-phase medium cannot simply be divided into two distinct branches. We also use the same method to estimate the mean feedback momentum and effective feedback radius per supernova in unresolved star clusters. These quantities retain similarly weak dependences on mean density and metallicity, but our two-phase model yields higher prefactors and thus larger mean momenta and effective radii. These larger values mainly reflect lower radiative losses at early evolution, when the blast wave in the two-phase ISM propagates primarily through the diffuse WNM.

\citet{Guo2025} studied the roles of cold-cloud evaporation and interface cooling during the early evolution of SNRs. Our results generally support their conclusions, but the reference backgrounds differ between the two studies. They compared remnants evolving in a cloudy medium with those in a uniform medium having the same density as the intercloud WNM. In contrast, we compare two-phase and uniform media with the same mean number density. The uniform reference medium in our study therefore includes, in an averaged sense, the mass contained in cold clouds, whereas theirs represents only the diffuse warm component. This difference in the comparison baseline leads to substantial quantitative differences in the global remnant properties, although both studies find that the momentum evolution is relatively insensitive to the ambient density and ISM structure.

\citet{kocjan2026} studied hot-phase generation by individual supernovae in a two-phase ISM and found that the maximum hot-gas mass is primarily controlled by the radiative cooling efficiency and ambient density, following $M_{\rm hot, max}\propto n_{\rm 0}^{-0.30}$. This differs from the power-law exponent of $-0.17$ found here, mainly because of the different temperature thresholds used to identify hot gas. When we adopt the same threshold of $2\times 10^4\,{\rm K}$ as \citet{kocjan2026}, we recover the same density dependence, $M_{\rm hot, max}\propto n_{\rm 0}^{-0.30}$. Other quantities, such as the shell-formation time, momentum, and radius, depend weakly on the temperature threshold, and our main conclusions are unaffected. In addition, \citet{kocjan2026} found that the gas contributing to the peak hot-phase mass originates predominantly from the warm ISM. This behavior indicates that supernova remnants tend to expand along low-density channels, supporting our interpretation of the radius evolution of individual remnants in a two-phase ISM.

\subsection{Limitations of This Study}

The main numerical limitation of this study is the spatial resolution. Although the global radial momentum and radius in the two-phase simulations are nearly converged at our adopted resolutions, this does not imply that the mixing layers and cooling processes at the shell--bubble interface are fully resolved. Numerical mixing may produce intermediate-temperature gas that cools efficiently, thereby affecting the interface cooling rate \citep{Fierlinger2016}.

The simulations also neglect magnetic fields, cosmic rays, self-gravity, and non-equilibrium ionization and chemistry. Magnetic fields may suppress thermal conduction perpendicular to the field lines \citep{Braginskii1965} and modify interface instabilities \citep{Ntormousi2017}, while cosmic rays may carry a fraction of the supernova energy and momentum. In addition, we neglect stellar winds, ionizing radiation, and other forms of feedback from massive stars. These processes can disperse dense gas and create low-density cavities before the first supernova explosion, changing the density environment of the early explosions and consequently affecting superbubble dynamics.

Finally, the current models adopt identical explosion energies, fixed explosion intervals, and explosion sites uniformly distributed within a sphere. In real star clusters, the supernova rate varies with time, and the stellar distribution may contain substructure. Most multiple-supernova models include only ten explosions, so some short-interval models provide limited coverage of the post-shell-formation stage. Although tests with one hundred supernovae at selected parameter combinations support the long-term applicability of our fitting relations, further validation over a more complete parameter range is required.

\subsection{Future Work}

Our next step is to apply the cluster-averaged momentum and effective feedback radius derived here to isolated-galaxy simulations, examine their effects on the star formation rate, ISM phase structure, and galactic outflows, and compare the results with existing supernova feedback models. The model is also expected to be used to investigate stellar feedback in high-redshift galaxies.

Another direction for further study is the evolution of spatially distributed supernovae when $R_{\rm bubble}/R_{\rm rand}<10$. In this regime, randomizing the explosion sites can either enhance or suppress the radial momentum, but the underlying mechanisms remain unclear. Expanding the parameter range, independently tracking the momentum contribution of each supernova, and examining the physical processes at interfaces during remnant overlap could help distinguish geometrical measurement effects from genuine dynamical changes and clarify their mechanisms.

Further high-resolution studies specifically targeting the shell--bubble interface could distinguish physical mixing from numerical mixing and identify the physical dependency of the mixing efficiency. Longer-term work could also incorporate cosmic rays, magnetic fields, stellar winds, and the vertical structure of galactic disks, extending the hydrodynamic superbubble model developed here to more realistic physical settings.

\section{Summary}\label{sec:summary}

In this study, we performed hydrodynamic simulations of supernova remnants in a two-phase ISM on a three-dimensional Cartesian grid using the GPU-accelerated adaptive-mesh-refinement code GAMER-2, expanding the work by \citet{Oku2022}. From single-supernova simulations in the two-phase medium, we derived power-law fitting relations for shell-formation time, radius, hot-gas mass, and radial momentum, and compared them with analytic predictions and previous numerical results. We then used these relations to normalize the momentum and radius evolution of superbubbles and investigated how their dynamics depend on the multiphase structure of the ISM, the temporal and spatial clustering of supernova events, and thermal conduction.

Our main conclusions and their implications are summarized below:

\begin{enumerate}

\item The early evolution of an individual remnant remains broadly consistent with the Sedov–Taylor solution, although cooling and evaporation at cold-cloud interfaces enhance energy losses and cause its radius to grow slightly more slowly than the ideal prediction. Its radial momentum remains well described by the analytic scaling (Figure~\ref{SIngleSN_1e51sweep}). Because the WNM occupies most of the volume, the shock propagates primarily through gas with a density substantially below the mean ISM density. Consequently, the shell-formation time and radius are approximately twice those predicted for a uniform medium with the same mean density, whereas the shell-formation momentum remains relatively close to the uniform-medium prediction; the final radial momentum is approximately $1.45$ times the momentum at shell formation.

\item For multiple supernovae, the radial momentum of a superbubble per supernova after shell formation decreases as the time interval of supernovae decreases (Figures~\ref{p_bubble_normalized} and~\ref{p_hat_normalized}). We introduce a dimensionless coefficient $A_{\rm c}$ (Equation~\ref{eq:Ac_definition}) to characterize the decline of the growth rate of the normalized radial momentum during the momentum-driven stage, and find
\begin{equation}
    A_{\rm c}\propto\Delta t_{\rm SN}^{0.14}.
\end{equation}
Within the parameter range explored here, $A_{\rm c}$ correlates more clearly with the absolute explosion interval than with either $\Delta t_{\rm SN}/t_{\rm sf}$ or $\Delta t_{\rm SN}/t_{\rm PDS}$ (Figure~\ref{Ac_plot}). We further find that shorter explosion intervals produce a more fragmented shell--bubble interface with a larger surface area, enhancing mixing and interface cooling and reducing the momentum contributed by each supernova (Figures~\ref{Interface_cooling} and~\ref{slice_10tsf}).

\item In real star clusters and OB associations, massive stars are spatially distributed. We identify a radial-momentum convergence condition between spatially distributed supernovae and colocated-injection models. We randomly place successive explosion sites within a sphere of radius $R_{\rm rand}$ centered on the box center. Our simulations show that the radial momenta approximately converge when
\begin{equation}
    \frac{R_{\rm bubble}}{R_{\rm rand}}\gtrsim10
\end{equation}
(Figure~\ref{Rrand_p_normalized}).
From this relation, we obtain the convergence condition on the number of supernovae $N_{\rm SN}$,
\begin{equation}
    N_{\rm SN}>
  1.9\times10^{-6}
  \left(\frac{R_{\rm rand}}{1~{\rm pc}}\right)^5
  n_0^{1.25}.
\end{equation}
For typical ambient ISM densities, this condition implies that the effects of spatially distributing supernovae can be neglected for compact clusters with radii below $5\,{\rm pc}$, whereas more extended OB associations require careful consideration using the criterion above.

\item We show that the dynamical importance of explicit thermal conduction cannot be assessed independently of the structure of the surrounding ISM (Appendix~\ref{sec:conduction}). For individual remnants in a two-phase medium, conductive evaporation of cold clouds before shell formation increases the density and cooling rate of the hot gas, reducing both the shell-formation and final momenta by approximately $15\%$. For superbubbles in a single-phase medium, switching off thermal conduction suppresses mass inflow from the shell, leaving a more diffuse, more slowly cooling bubble interior that remains overpressured for longer. In a two-phase medium, however, turbulent mixing induced by hydrodynamic instabilities provides additional channels for mass inflow. These processes partially compensate for conductive evaporation, reducing the sensitivity of superbubble dynamics to explicit thermal conduction.

\item By combining our superbubble fitting relations with the ICMF, we estimate the mean feedback momentum and effective feedback radius per supernova in unresolved star clusters,
\begin{align}
\hat{p}&=2.4\times10^{5}\,M_\odot\,{\rm km\,s^{-1}}
~n_{\rm 0}^{-0.057}
\Lambda_{6,-22}^{-0.17},\\
\hat{R}&=100\,{\rm pc}\times
n_{\rm 0}^{-0.25}
\Lambda_{6,-22}^{-0.025}.
\end{align}

\end{enumerate}

This study calibrates superbubble evolution using a dense parameter grid covering a range of environmental conditions and explosion intervals, and quantifies the effect of the supernova interval on the late-time momentum growth rate. This allows the feedback model to capture variations in momentum injection efficiency with the degree of temporal clustering. In addition, incorporating a two-phase ISM background and explicit thermal conduction allows the model to account for both the inhomogeneous structure of the medium and conductive energy exchange between cold and hot gas. The convergence criterion for randomized explosion sites further establishes the conditions under which the colocated-injection fitting relations apply to star clusters and OB associations of finite spatial extent. Together, these results provide more extensive parameter calibration, a more physically motivated description of the environment, and a more clearly defined range of applicability, offering a practical basis for modeling unresolved clustered-supernova feedback in isolated-galaxy and cosmological simulations.

\begin{acknowledgments}
KN acknowledges support from JSPS KAKENHI grants 24H00002, 24H00241, JP25K01032. 
KN and YO are supported by the JSPS International Leading Research (ILR) project, JP22K21349. 
KN also acknowledges support from the Kavli IPMU, the World Premier Research Center Initiative (WPI), UTIAS, and the University of Tokyo.
YO acknowledges support from the Graduate School of Science at the University of Osaka.
ChatGPT-5 (OpenAI 2025) and Claude (Anthropic 2026) were used to help format tables and figures and polish the language. The authors carefully reviewed, edited, and verified all text generated by these tools for accuracy and assume full responsibility for the outcome.

\end{acknowledgments}

\appendix
\renewcommand*{\theHequation}
{appendix.\Alph{section}.\arabic{equation}}

\section{Conduction On/Off Test}\label{sec:conduction}

We test the effect of thermal conduction on the evolution of single and multiple supernovae by switching the thermal-conduction module on and off. The impact of thermal conduction on superbubble evolution depends on the uniformity of the background medium. To avoid possible numerical artifacts caused by the excessively high symmetry of a uniform background, we compare a single-phase isothermal background similar to that used by \citet{Oku2022} with our two-phase ISM. For the single-phase background we evolve the initial turbulent background to $1\,{\rm Myr}$ and reset the velocity field in the entire box when the first supernova is injected.

\subsection{Single Supernova}

\begin{figure}
    \centering
    \includegraphics[width=1\linewidth]{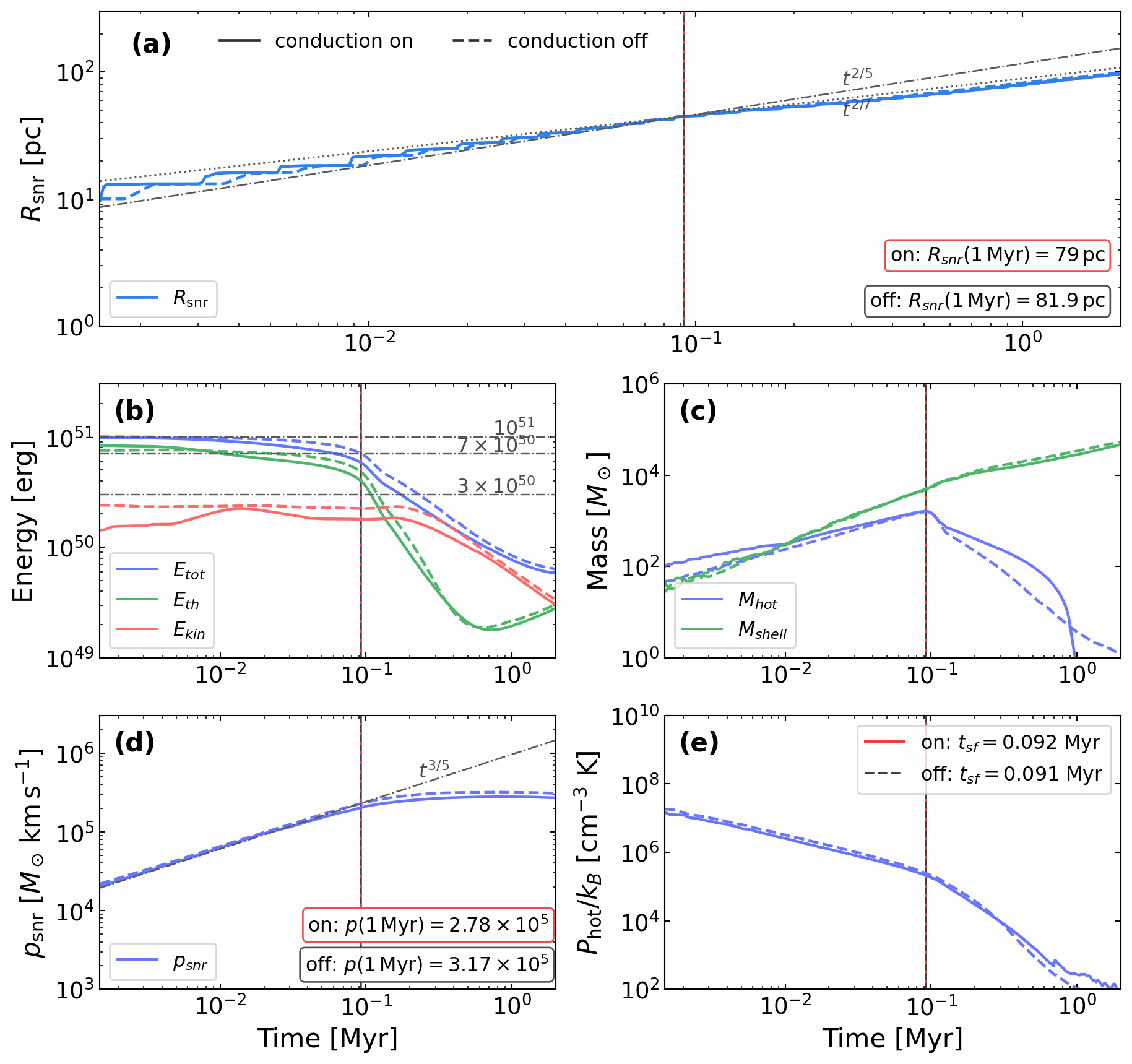}
    \caption{Evolution of physical quantities versus time with and without thermal conduction for single supernovae in a two-phase ISM. We show here the median over ten simulations. Vertical lines indicate the shell-formation time; solid curves show the thermal-conduction model, and dashed curves show the non-conduction model. The gray reference lines indicate $R\propto t^{2/5}$ (dot-dashed) and $R\propto t^{2/7}$ (dotted) in panel~(a), $p\propto t^{3/5}$ (dot-dashed) in panel~(d), and energy of $10^{51}$, $7\times10^{50}$, and $3\times10^{50}\,{\rm erg}$ in panel~(b).}
    \label{Conduction_S2P}
\end{figure}

Using ten fixed turbulent seeds, we run two sets of simulations for the same initial condition, $n_{\rm H}=1\,{\rm cm}^{-3}$ and $Z/Z_\odot=1$. In the two sets, thermal conduction is turned on and off, respectively. Figure~\ref{Conduction_S2P} shows the median evolution of SNR quantities.

\begin{figure}
    \centering
    \includegraphics[width=1\linewidth]{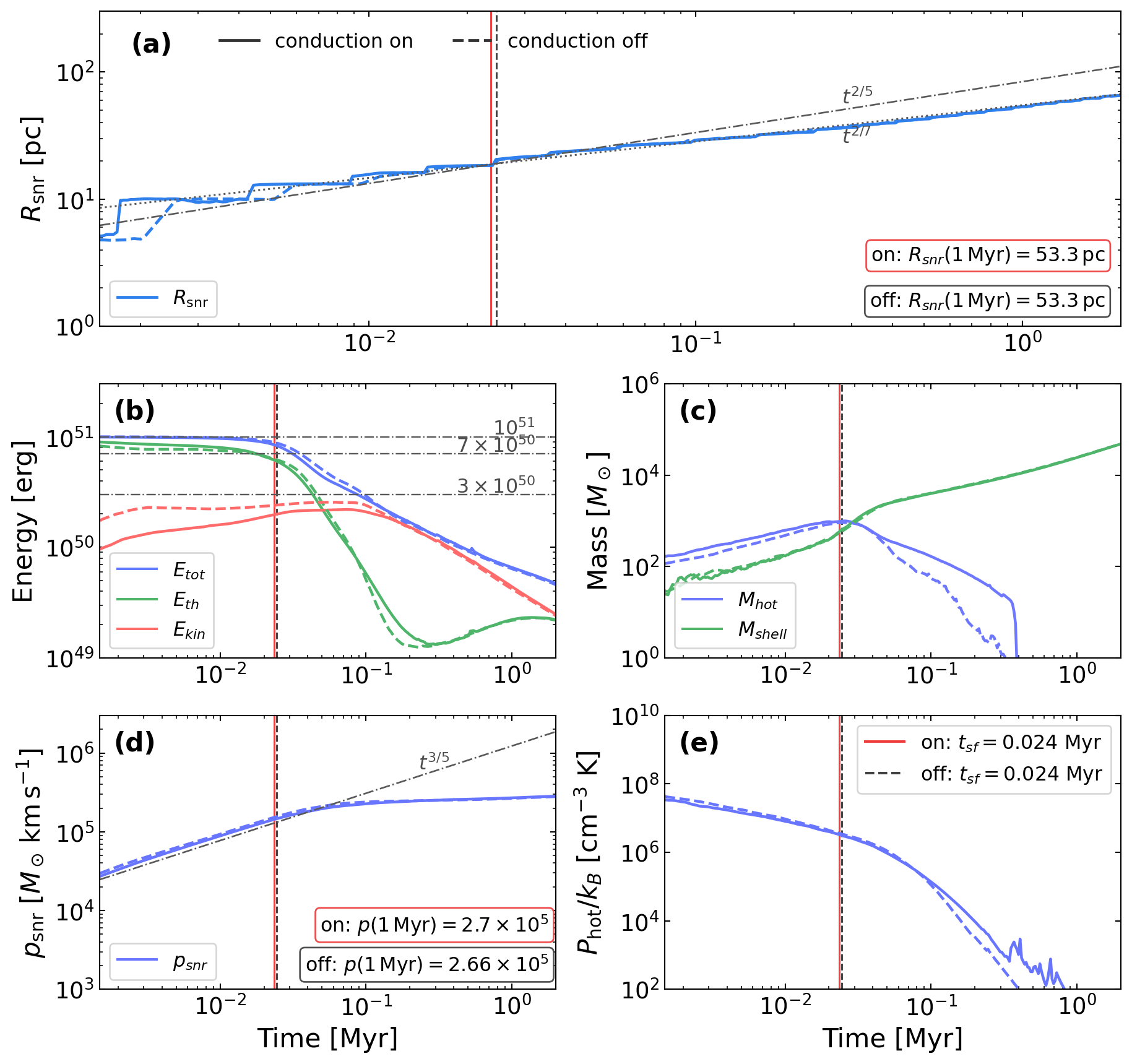}
    \caption{Same as Figure~\ref{Conduction_S2P}, but with a single-phase isothermal ISM background.}
    \label{Conduction_SU}
\end{figure}

At early times, when the shock sweeps over dense cold clouds, the clouds are not completely heated. After entering the hot interior, they experience strong thermal conduction at their interfaces. Evaporation of the cold clouds produces local inflows, transferring mass from the clouds into the hot gas. This leads to a significantly larger hot-gas mass at early times in the simulations with thermal conduction than in those without it. Evaporation from cold clouds significantly increases the density of hot gas in the early stages of evolution, enhancing the hot gas’s radiative cooling and leading to more severe energy losses. Before shell formation, the conduction model has already lost about 40\% of its total energy through radiative cooling, whereas the non-conduction model has lost less than 30\%. This more efficient cooling slightly advances the shell-formation time and leads to lower momentum and energy at shell formation in the conduction model.

After shell formation, hot gas inside the shell moves faster than the shell and gradually accumulates and cools near the inner surface of the shell. Through thermal conduction, part of the thermal energy is transferred from the hot gas to the shell, causing shell gas to expand and evaporate into inflows that contribute mass to the hot phase. Compared with the non-conduction simulations, the hot-gas mass decreases more slowly after shell formation, the gas inside the shell is denser, and the hot gas cools more efficiently overall, eventually cooling to approximately the equilibrium temperature of the background ISM. However, the post-shell-formation effect of thermal conduction on SNR dynamics is negligible. The difference in the dynamical evolution of the two models is mainly determined by their differences before shell formation.

Compared with the non-conduction model, the conduction model differs only slightly in shell-formation time and radius. However, the mass of hot gas increases significantly both in the early stages and after the shell forms. The radial momentum at shell formation is lower by about 15\%, and the final momentum is also lower by about 15\%.

Figure~\ref{Conduction_SU} shows the median evolution of SNR quantities in a single-phase ISM background.
The evaporation of cold clouds is absent in the single-phase ISM background, and the early evolution predicted by the thermal-conduction and non-conduction models is highly consistent. Although the hot-gas mass can still differ significantly after shell formation, the late-stage evolution has a negligible effect on the overall dynamical properties of the supernova remnant. The radius and momentum evolutions remain very similar throughout the simulation period.

\subsection{Multiple Supernovae}\label{sec:conduction_Multi}

In both backgrounds, we use the same parameters for the conduction on/off tests: $n_{\rm H}=1$, $Z/Z_\odot=1$, and $\Delta t_{\rm SN}=0.1\,{\rm Myr}$. For each case, we use ten fixed turbulent seeds and analyze the median of the ten simulations.

\begin{figure}
    \centering
    \includegraphics[width=1\linewidth]{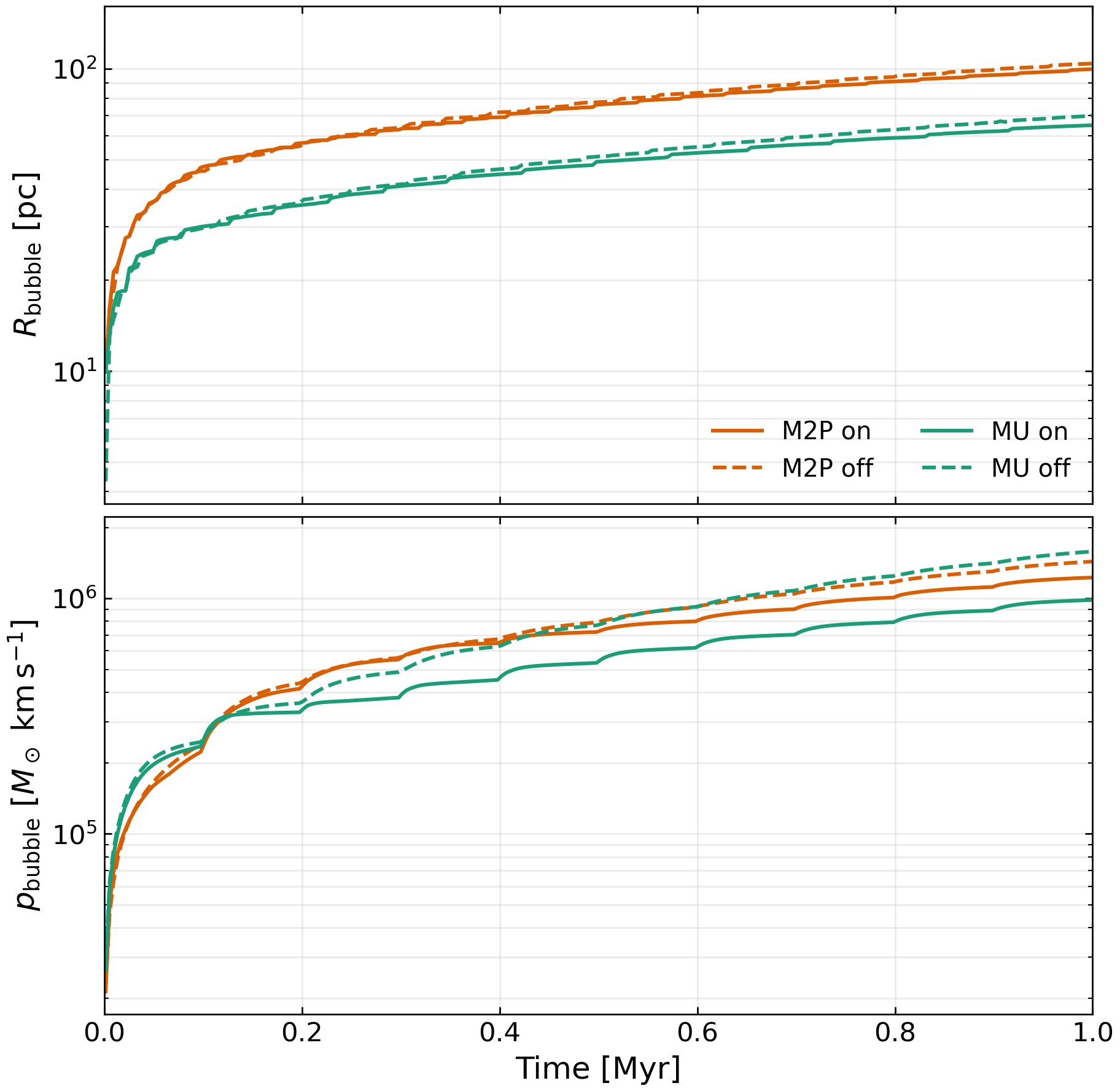}
    \caption{Evolution of superbubble radius and radial momentum as a function of time, with and without thermal conduction in single-phase and two-phase ISM backgrounds. Solid curves show the thermal-conduction model, and dashed curves show the non-conduction model. Green curves show the evolution of multiple supernovae in a uniform single-phase ISM (MU), and orange curves show the evolution of multiple supernovae in a two-phase ISM (M2P).}
    \label{Conduction_MU&M2P}
\end{figure}

Figure~\ref{Conduction_MU&M2P} shows the evolution of superbubble radius and radial momentum as a function of time. The solid lines represent simulations that include explicit thermal conduction, while the dashed lines represent simulations without thermal conduction. Green curves show the evolution of multiple supernovae in a uniform single-phase ISM (MU), and orange curves show the evolution of multiple supernovae in a two-phase ISM (M2P).

In the single-phase background, when thermal conduction is turned off, the hot interior remains diffuse because conductive evaporation of the dense shell is absent and mass loading from the shell is weak. The low interior density, together with inefficient mixing across the hot–cold interface, strongly suppresses radiative energy losses. As a result, the hot gas retains its thermal energy more efficiently and remains overpressurized relative to the surrounding medium. The thermal energy and pressure therefore decline much more slowly than in the conduction model, allowing the residual interior pressure to continue exerting an outward force on the expanding shell. Even so, the radius and momentum evolution of the superbubble remain far below the pressure-driven Weaver solution discussed by \citet{Weaver1977}, and are better described by a momentum-driven model \citep{Avedisova1972}.
Consequently, relative to the conduction model, the non-conduction model yields a final radial momentum that is approximately 60\% higher and produces a slightly larger superbubble radius.
In a two-phase ISM, nonlinear instabilities are enhanced, making mixing at the shell--bubble interface more efficient.

\citet{ElBadry2019} proposed a parameterization of the mixing efficiency:
\begin{equation}
\lambda\delta v\sim\frac{\Delta t_{\rm SN}v_{\operatorname{rel}}^2}{\rho_{\rm high}/\rho_{\rm low}}.
\end{equation}
Here $\rho_{\rm high}$ and $\rho_{\rm low}$ are the densities of the shell and the hot interior, respectively, and $v_{\operatorname{rel}}$ is the tangential velocity difference across the mixing interface. 
We use this parameter to evaluate the mixing efficiency and compare it with the energy-loss rate due to radiative cooling at the interface.

\begin{figure}
    \centering
    \includegraphics[width=1\linewidth]{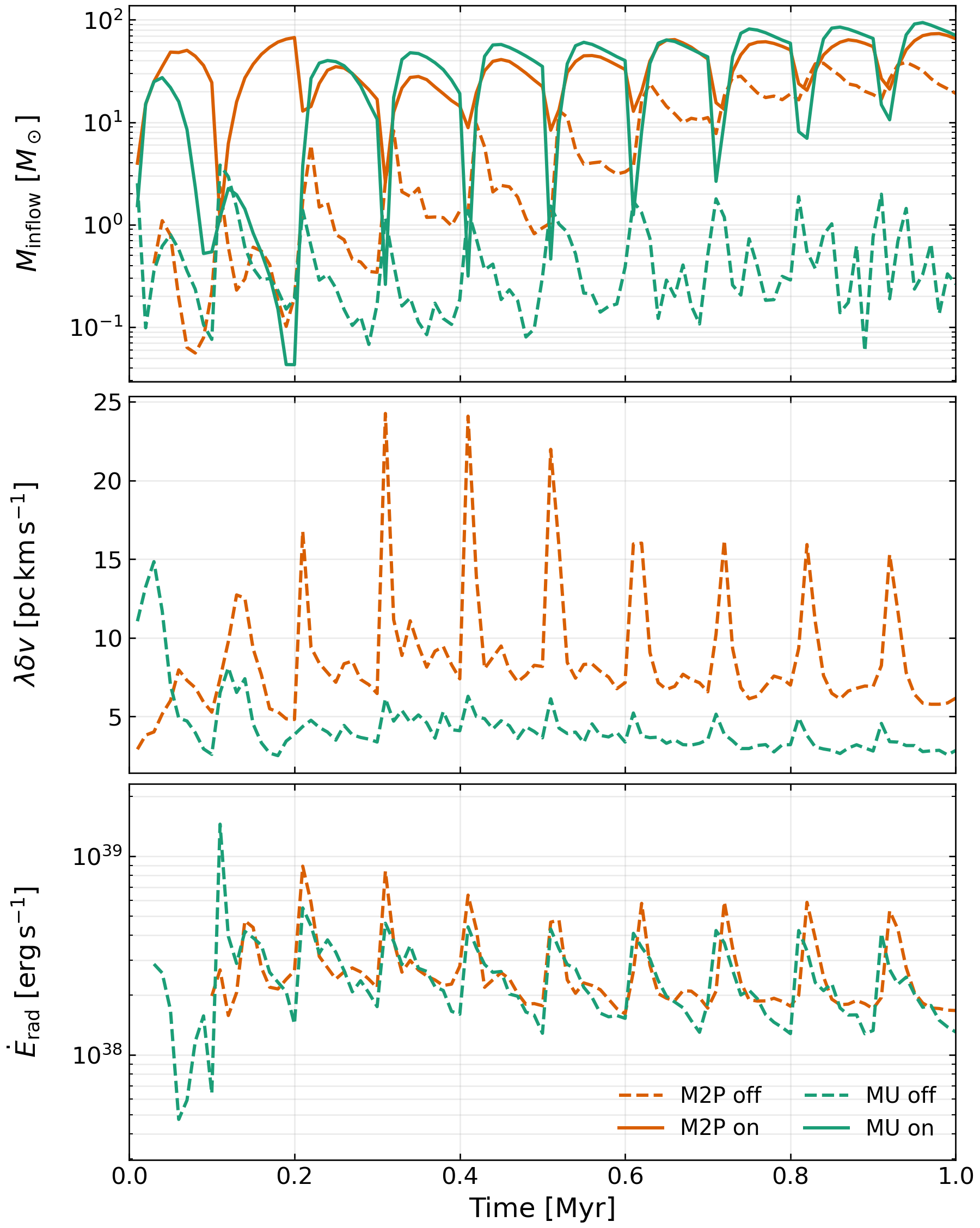}
    \caption{From top to bottom, the panels show the time evolution of the inflowing gas mass, the parameterized mixing efficiency, and the energy-loss rate due to radiative cooling at the interface. The inflowing gas mass is defined as the total mass of cells with radial velocities $v<-5\,{\rm km\,s^{-1}}$. Solid curves show the thermal-conduction model, and dashed curves show the non-conduction model. Green curves show the evolution of multiple supernovae in a uniform single-phase ISM (MU), and orange curves show the evolution of multiple supernovae in a two-phase ISM (M2P).}
    \label{Mix_and_inflow}
\end{figure}

As shown in Figure~\ref{Mix_and_inflow}, after shell formation, interface mixing is substantially more efficient in the two-phase ISM than in the single-phase background (middle panel). The enhanced mixing not only increases radiative cooling at the interface (lower panel), but also entrains shell material into the hot interior, producing a substantial mass inflow (upper panel). Although this inflow remains weaker than that in the conduction model, it is sufficient to increase the density of the hot interior and thereby enhance radiative energy losses. Consequently, the subsequent evolution of the thermal energy and hot-gas pressure more closely resembles that in the conduction model.

As a result, the effect of thermal conduction on the dynamical evolution of the superbubble in the two-phase background is diluted by mixing and is therefore less pronounced than in the single-phase background. The final radial momenta differ by only about 17\%, and the radii differ by an even smaller amount.

\section{Resolution Test}\label{sec:resolution_test}

In this section, we perform simulations at both higher and lower resolutions to examine numerical convergence with resolution. The tested resolutions are 1, 2, 3, 4.5, and 6 pc, while all other parameters are the same as those in Section~\ref{sec:conduction_Multi}.

\begin{figure}
    \centering
    \includegraphics[width=1\linewidth]{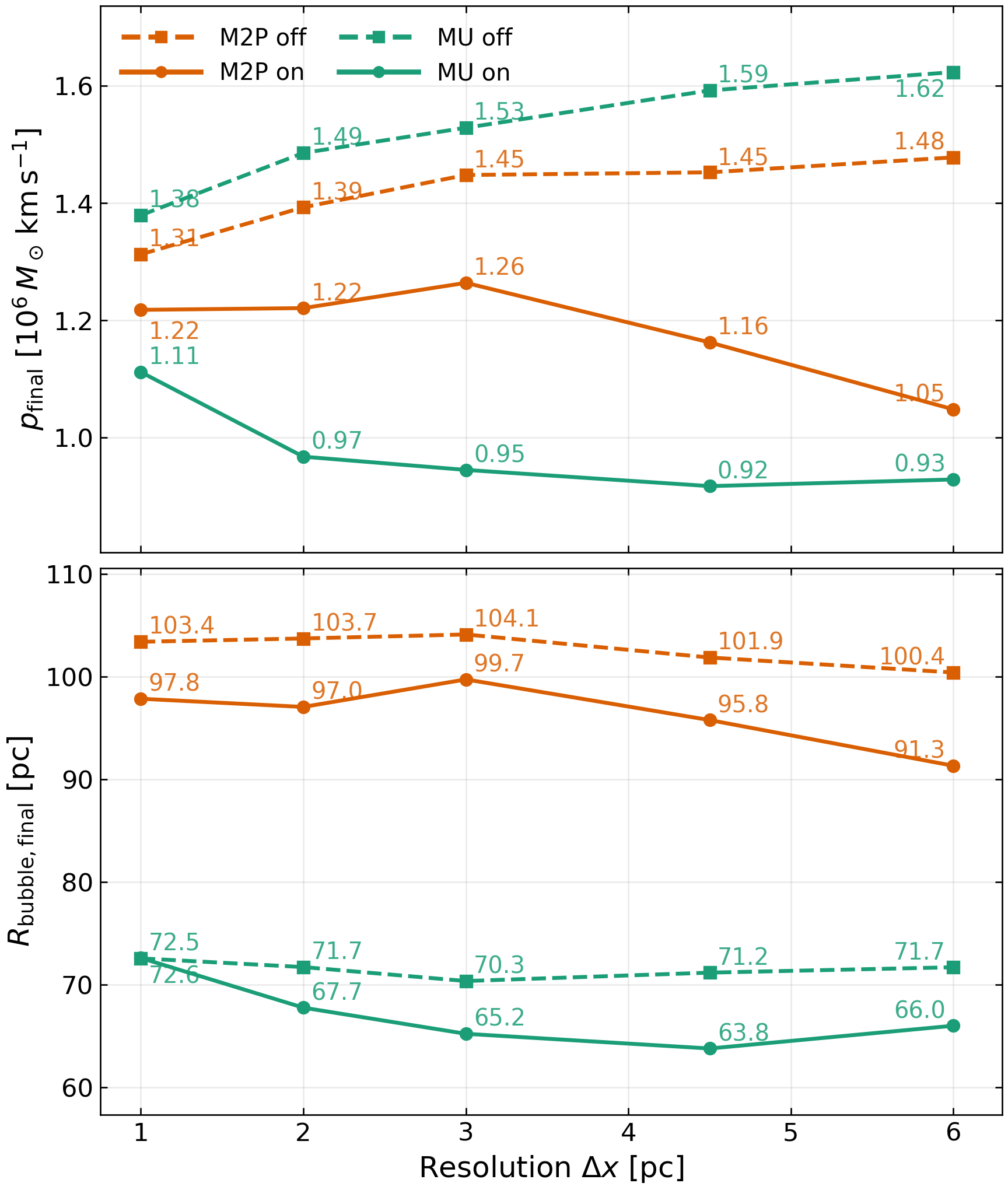}
    \caption{Final radial momentum (top) and superbubble radius (bottom) as functions of spatial resolution. Orange and green curves show the two-phase and single-phase ISM backgrounds, respectively. Solid and dashed curves correspond to simulations with thermal conduction enabled and disabled, respectively. The annotated numbers give the measured values in each run.}
    \label{resolution_test}
\end{figure}

Figure~\ref{resolution_test} shows the final radial momentum and superbubble radius at the tested resolutions. We find that the final radial momentum and superbubble radius in the two-phase ISM simulations with thermal conduction are nearly converged at resolutions of $\Delta x\leq 3\,{\rm pc}$. By contrast, the single-phase ISM simulations have not yet reached convergence even at $\Delta x=1\,{\rm pc}$, consistent with the convergence difficulties discussed by \citet{ElBadry2019}. But the overall results are not largely different even at $\Delta x \leq 6\,{\rm pc}$.
For the parameters examined in this resolution test, these results support the numerical robustness of the global momentum and radius evolution discussed in the main text for the two-phase models with thermal conduction. However, the differences in final radial momentum among the different physical setups decrease with increasing resolution, indicating that the quantitative magnitude of these differences remains resolution dependent. Nevertheless, the conclusions of the preceding thermal-conduction tests remain qualitatively valid over the tested resolution range.

\citet{Fierlinger2016} noted that numerical mixing at interfaces can enhance radiative energy losses and potentially lead to ``catastrophic cooling.'' Stronger numerical mixing at coarser resolution may contribute to enhanced cooling in our simulations. However, the final radial momentum and radius of the two-phase models with thermal conduction vary only modestly as the resolution is increased from $3$ to $1\,{\rm pc}$. These tests indicate that numerical mixing does not prevent numerical convergence of the global dynamical quantities in the two-phase ISM simulations with thermal conduction for the parameter range explored here.

\section{Analytic Theory}\label{sec:analytic_theory}
\setcounter{equation}{0}

In this section, we review the analytic theory for the dynamical evolution of single supernova remnants and superbubbles.

\subsection{Analytic theory of a single Supernova}

The evolution of a single supernova remnant can be divided into four stages: the free-expansion phase, the Sedov--Taylor (ST) phase, the pressure-driven snowplow (PDS) phase, and the momentum-conserving snowplow (MCS) phase \citep{OstrikerMcKee1988}. We denote the supernova energy by $E_{\rm SN}$ and the ejecta mass by $M_{\rm SN}$.

During the free-expansion phase, the ejecta mass is much larger than the swept-up interstellar mass, and the ejecta expands outward at an approximately constant velocity. Therefore,
\begin{align}
    v_{\rm ej}&=\sqrt{\frac{2E_{\rm SN}}{M_{\rm ej}}}\\
    R&\propto t
\end{align}
The free-expansion phase ends when the swept-up mass becomes comparable to the ejecta mass. The duration of this stage is negligible compared with the total simulation time, and our spatial and temporal resolution cannot resolve this phase.

During the Sedov--Taylor (ST) phase, the ejecta mass, ambient pressure, and energy losses are negligible, and the SNR evolution is described by the ST self-similar solution for an adiabatic blast wave \citep{Taylor1950,Sedov1959,Draine2011}. The ambient density $\rho_0$ is now dynamically important, and the post-shock quantities can be obtained from the pre-shock quantities using the Rankine--Hugoniot conditions. Therefore, the SNR evolution depends only on $E_{\rm SN}$ and $\rho_0$. The only dimensionless combination of $r$, $t$, $E_{\rm SN}$, and $\rho_0$ is
\begin{align}
    r\left(\frac{\rho_0}{E_{\rm SN}t^2}\right)^{1/5}
\end{align}
Thus,
\begin{align}
    R&=\xi_0 \left( \frac{E_{\rm SN}t^2}{\rho_0}\right)^{1/5}\propto t^{2/5}
    \label{eq:R_evoST_Phase_theory}
\end{align}
where $\xi_0$ is a dimensionless coefficient. For the ST solution with $\gamma=5/3$ for a monatomic ideal gas, $\xi_0=1.15$ \citep{Draine2011}. The radial momentum is
\begin{align}
   p=\sigma E_{\rm SN}^{4/5}\rho_0^{1/5}t^{3/5}\propto t^{3/5}
   \label{eq:p_evoST_Phase_theory}
\end{align}
where $\sigma$ is a dimensionless coefficient. When radiative cooling becomes important, shocked gas accumulates behind the shock and forms a cold dense shell, marking the end of the ST phase. The shell-formation time $t_{\rm sf}$ can be defined as the earliest cooling time among all shocked gas elements. If a gas element is shocked at time $t_{\rm s}$ and has a cooling time $t_{\rm cool}=e/(-de/dt)$, where $e$ is the internal energy, then the shell-formation time is the minimum of the sum $t_{\rm sf}=\min\left(t_{\rm s}+t_{\rm cool}\right)$. Assuming a helium abundance of 10\%, we have
\begin{equation}
    t_{\rm s}+t_{\rm cool}=t_{\rm s}+\frac{2.3}{1.2}\frac{k_{\rm B}T_{\rm ST}}{\left(\gamma +1\right)n_{\rm H}\Lambda}
    \label{eq:t_sf_define}
\end{equation}
where $n_{\rm H}$ is the hydrogen-nucleus number density, $T_{\rm ST}=T_{\rm ST}\left(E_{\rm SN}, n_{\rm H}, t_{\rm s}\right)$ is the post-shock temperature of the gas element, obtained from the Sedov--Taylor solution and the Rankine--Hugoniot conditions \citep{KimOstriker2015,Oku2022}, and $\Lambda=\Lambda \left(T_{\rm ST}\right)$ is the gas cooling function.
It is worth noting that, for ease of operation, we operationally identify $t_{\rm sf}$ in the simulations as the time at which $M_{\rm hot}$ reaches its maximum. The two criteria characterize the same physical transition.
We adopt the expression for the shell-formation time given in Equation~(6) of \citet{Oku2022}:
\begin{align}
t_{\rm sf}&=\min\left(t_{\rm s}+t_{\rm cool}\right)\\
&=0.045\,{\rm Myr}
\,E_{\rm 51}^{0.22}
\,n_{\rm 0}^{-0.55}
\,\Lambda_{6,-22}^{-0.33}
\label{eq:t_sf_theory}
\end{align}
where $E_{\rm 51}={E_{\rm SN}}/{10^{51}{\rm erg}}$, $n_{\rm 0}= n_{\rm H}/{{\rm cm}^{-3}}$, and $\Lambda_{6,-22}$ is the value of the cooling function $\Lambda$ at $T=10^6\,{\rm K}$ and also parameterizes its metallicity dependence. It is defined as
\begin{equation}
\Lambda_{6,-22}(Z)
=
\max\left(1.9-0.85\frac{Z}{Z_\odot},\,1.05\right)
\frac{Z}{Z_\odot}
+
10^{-1.33}.
\label{eq:Lambda6,22}
\end{equation}
Substituting Equation~(\ref{eq:t_sf_theory}) back into the ST self-similar solution gives the shell-formation radius and momentum:
\begin{align}
R_{\rm snr,sf}
&=
23\,{\rm pc}
\,E_{\rm 51}^{0.29}
\,n_{\rm 0}^{-0.42}
\,\Lambda_{6,-22}^{-0.13}
,
\label{eq:R_sf_theory}
\\
p_{\rm sf}
&=
2.2\times10^{5}\,M_\odot\,{\rm km\,s^{-1}}
\,E_{\rm 51}^{0.93}
\,n_{\rm 0}^{-0.13}
\,\Lambda_{6,-22}^{-0.19}
.
\label{p_sf_theory}
\end{align}
In the PDS phase, the cold dense shell is driven by the hot gas in the interior. If radiative cooling and heat exchange in the hot gas are neglected, the hot gas expands adiabatically. Assuming that the hot-gas mass is negligible compared with the shell mass, the adiabatic relation and momentum equation are
\begin{align}
    P_{\rm hot}\left(\frac{4\pi}{3}R^3\right)^\gamma&=const.\\
    \frac{d}{dt}\left(\frac{4\pi}{3}R^3\rho_0\dot{R}\right) &= 4\pi R^2 P_{\rm hot}
\end{align}
Solving these equations gives
\begin{align}
    R&\propto t^{2/7},
    \label{eq:R_evoPDS_theory}
    \\
P_{\rm hot}&\propto t^{-10/7},\\
p=\frac{4\pi}{3}R^3\rho_0\dot{R} &\propto t^{1/7}
\end{align}
In practice, however, the ideal PDS assumptions are not fully satisfied. Efficient heat exchange occurs between the shell and the hot gas, and gas inflow further enhances radiative cooling in the hot phase. As a result, the hot-gas pressure declines faster than the ideal prediction, and the radial momentum grows much more slowly than the theoretical value, as discussed below.
The PDS phase ends when the pressure inside the shell becomes equal to the ambient pressure outside the shell; we denote this time by $t_{\rm PDS}$. During the MCS phase, the shell momentum is conserved:
\begin{align}
    \frac{d}{dt}\left(\frac{4\pi}{3}R^3\rho_0\dot{R}\right)&=0\\
    \Rightarrow R&\propto t^{1/4}
\end{align}
\subsection{Analytic theory of Superbubbles}

In realistic galaxies, supernovae often occur in star clusters, where their progenitors are spatially close to one another and form at nearly the same time. Supernova events in clusters therefore occur successively, repeatedly injecting energy and momentum into the ISM and creating large cavities known as superbubbles.
Before shell formation, the evolution of a superbubble is analogous to the ST phase of a single supernova. We treat successive supernovae as continuous energy injection into the ISM. If each supernova has energy $E_{\rm SN}$ and the time interval between events is $\Delta t_{\rm SN}$, then the energy injection rate is $E_{\rm SN}/\Delta t_{\rm SN}$. By time $t$, the total energy injected into the ISM is $E_{\rm SN}t/\Delta t_{\rm SN}$. Substituting this expression into Equations~(\ref{eq:R_evoST_Phase_theory}) and~(\ref{eq:p_evoST_Phase_theory}) gives the ST-phase scalings for superbubbles:
\begin{align}
    R&\propto t^{3/5}\label{eq:multi_r_evo_ST}\\
    p&\propto t^{7/5}\label{eq:multi_p_evo_ST}
\end{align}
After shell formation, the evolution can be described by two limiting models: the pressure-driven model \citep{Weaver1977} and the momentum-driven model \citep{Avedisova1972}. Although recent studies suggest that post-shell-formation superbubble evolution follows the momentum-driven model \citep{Kim2017,Oku2022}, we review both models here. Both models assume that the hot-gas mass inside the shell is negligible compared with the shell mass.

\subsubsection{Pressure Driven Model}

In this model, each supernova maintains the hot-gas pressure by injecting energy into the hot interior, thereby driving the shell expansion. The hot-gas pressure is assumed to be spatially uniform. Since the hot-gas mass is neglected, the momentum equation is
\begin{equation}
       \frac{d}{dt}\left(\frac{4\pi}{3}R^3\rho_0\dot{R}\right) = 4\pi R^2 P_{\rm hot}
\end{equation}
We further assume that the internal energy of the hot gas is much larger than its kinetic energy, and that the hot gas has neither radiative cooling nor heat exchange, losing energy only through work done on the shell. The first law of thermodynamics then gives
\begin{equation}
    \frac{d}{dt}\left(\frac{3}{2}P_{\rm hot}\frac{4\pi}{3}R^3 \right)=\frac{E_{\rm SN}}{\Delta t_{\rm SN}}-4\pi R^2P_{\rm hot}\dot{R}
\end{equation}
Solving this equation gives
\begin{align}
    R&\propto t^{3/5}\\
    p&=\frac{4\pi}{3}R^3\rho_0\dot{R}\propto t^{7/5}
\end{align}
\subsubsection{Momentum Driven Model}

In this model, each supernova drives the shell expansion by injecting momentum directly into the shell. We assume that after shell formation, each supernova contributes the same radial momentum $\hat{p}$ to the shell. The momentum equation is
\begin{equation}
       \frac{d}{dt}\left(\frac{4\pi}{3}R^3\rho_0\dot{R}\right) = \frac{\hat{p}}{\Delta t_{\rm SN}}.
\end{equation}
Solving this equation gives
\begin{align}
    R&\propto t^{1/2}\label{eq:multi_r_evo_MDM}\\
    p&=\frac{4\pi}{3}R^3\rho_0\dot{R}\propto t\label{eq:multi_p_evo_MDM}
\end{align}
In practice, however, the assumptions of the ideal momentum-driven model are not fully satisfied. The momentum contributed by each individual supernova continues to decrease for some time after shell formation. This slows the post-shell-formation growth of both the superbubble radius and radial momentum, causing their final values to fall below the theoretical predictions.

\bibliography{reference}{}

@article{ElBadry2019,
    author = {El-Badry, Kareem and Ostriker, Eve C and Kim, Chang-Goo and Quataert, Eliot and Weisz, Daniel R},
    title = {Evolution of supernovae-driven superbubbles with conduction and cooling},
    journal = {Monthly Notices of the Royal Astronomical Society},
    volume = {490},
    number = {2},
    pages = {1961-1990},
    year = {2019},
    month = {12},
    issn = {0035-8711},
    doi = {10.1093/mnras/stz2773},
    url = {https://doi.org/10.1093/mnras/stz2773},
    eprint = {https://academic.oup.com/mnras/article-pdf/490/2/1961/30194823/stz2773.pdf},
}

@article{KimOstriker2015,
doi = {10.1088/0004-637X/802/2/99},
url = {https://doi.org/10.1088/0004-637X/802/2/99},
year = {2015},
month = {mar},
publisher = {The American Astronomical Society},
volume = {802},
number = {2},
pages = {99},
author = {Kim, Chang-Goo and Ostriker, Eve C.},
title = {MOMENTUM INJECTION BY SUPERNOVAE IN THE INTERSTELLAR MEDIUM},
journal = {The Astrophysical Journal}
}

@article{Kobayashi2023,
doi = {10.3847/1538-4357/ace34e},
url = {https://doi.org/10.3847/1538-4357/ace34e},
year = {2023},
month = {aug},
publisher = {The American Astronomical Society},
volume = {954},
number = {1},
pages = {38},
author = {Kobayashi, Masato I. N. and Iwasaki, Kazunari and Tomida, Kengo and Inoue, Tsuyoshi and Omukai, Kazuyuki and Tokuda, Kazuki},
title = {Metallicity Dependence of Molecular Cloud Hierarchical Structure at Early Evolutionary Stages},
journal = {The Astrophysical Journal}
}

@article{Oku2022,
   title={Osaka Feedback Model. II. Modeling Supernova Feedback Based on High-resolution Simulations},
   volume={262},
   ISSN={1538-4365},
   url={http://dx.doi.org/10.3847/1538-4365/ac77ff},
   DOI={10.3847/1538-4365/ac77ff},
   number={1},
   journal={The Astrophysical Journal Supplement Series},
   publisher={American Astronomical Society},
   author={Oku, Yuri and Tomida, Kengo and Nagamine, Kentaro and Shimizu, Ikkoh and Cen, Renyue},
   year={2022},
   month=Aug, pages={9} 
}

@article{SutherlandDopita1993,
  title={Cooling functions for low-density astrophysical plasmas},
  author={Sutherland, Ralph S and Dopita, Michael A},
  journal={Astrophysical Journal Supplement Series},
  ISSN={0067-0049},
  volume={88},
  number={1},
  pages={253--327},
  year={1993}
}

@article{Townsend2009,
doi = {10.1088/0067-0049/181/2/391},
url = {https://doi.org/10.1088/0067-0049/181/2/391},
year = {2009},
month = {mar},
publisher = {The American Astronomical Society},
volume = {181},
number = {2},
pages = {391},
author = {Townsend, R. H. D.},
title = {AN EXACT INTEGRATION SCHEME FOR RADIATIVE COOLING IN HYDRODYNAMICAL SIMULATIONS},
journal = {The Astrophysical Journal Supplement Series}
}

@article{Parker1953,
  title={Instability of thermal fields.},
  author={Parker, Eugene N},
  journal={Astrophysical Journal},
  volume={117},
  pages={431},
  year={1953}
}

@BOOK{Spitzer1962,
       author = {{Spitzer}, L.},
        title = "{Physics of Fully Ionized Gases}",
         year = 1962,
       adsurl = {https://ui.adsabs.harvard.edu/abs/1962pfig.book.....S}
}

@article{Schive2018,
  title="{GAMER-2: a GPU-accelerated adaptive mesh refinement code -- accuracy, performance, and scalability}",
  author={Schive, Hsi-Yu and ZuHone, John A and Goldbaum, Nathan J and Turk, Matthew J and Gaspari, Massimo and Cheng, Chin-Yu},
  journal={Monthly Notices of the Royal Astronomical Society},
  volume={481},
  number={4},
  pages={4815--4840},
  year={2018},
  publisher={Oxford University Press}
}

@article{Courant1928,
  title   = {Über die partiellen Differenzengleichungen der mathematischen Physik},
  author  = {Courant, R. and Friedrichs, K. and Lewy, H.},
  journal = {Mathematische Annalen},
  year    = {1928},
  volume  = {100},
  number  = {1},
  pages   = {32--74},
  doi     = {10.1007/BF01448839},
  url     = {https://doi.org/10.1007/BF01448839},
  issn    = {1432-1807},
}

@ARTICLE{Weaver1977,
       author = {{Weaver}, R. and {McCray}, R. and {Castor}, J. and {Shapiro}, P. and {Moore}, R.},
        title = "{Interstellar bubbles. II. Structure and evolution.}",
      journal = {\apj},
         year = 1977,
        month = dec,
       volume = {218},
        pages = {377-395},
          doi = {10.1086/155692},
       adsurl = {https://ui.adsabs.harvard.edu/abs/1977ApJ...218..377W}
}

@ARTICLE{Avedisova1972,
       author = {{Avedisova}, V.~S.},
        title = "{Formation of Nebulae by Wolf-Rayet Stars.}",
      journal = {\sovast},
         year = 1972,
        month = apr,
       volume = {15},
        pages = {708},
       adsurl = {https://ui.adsabs.harvard.edu/abs/1972SvA....15..708A}
}

@article{Kim2017,
doi = {10.3847/1538-4357/834/1/25},
url = {https://doi.org/10.3847/1538-4357/834/1/25},
year = {2017},
month = {dec},
publisher = {The American Astronomical Society},
volume = {834},
number = {1},
pages = {25},
author = {Kim, Chang-Goo and Ostriker, Eve C. and Raileanu, Roberta},
title = {SUPERBUBBLES IN THE MULTIPHASE ISM AND THE LOADING OF GALACTIC WINDS},
journal = {The Astrophysical Journal}
}

@BOOK{Draine2011,
       author = {{Draine}, Bruce T.},
        title = "{Physics of the Interstellar and Intergalactic Medium}",
         year = 2011,
       adsurl = {https://ui.adsabs.harvard.edu/abs/2011piim.book.....D}
}

@article{Farcy2022,
    author = {Farcy, Marion and Rosdahl, Joakim and Dubois, Yohan and Blaizot, Jérémy and Martin-Alvarez, Sergio},
    title = {Radiation-magnetohydrodynamics simulations of cosmic ray feedback in disc galaxies},
    journal = {Monthly Notices of the Royal Astronomical Society},
    volume = {513},
    number = {4},
    pages = {5000-5019},
    year = {2022},
    month = {07},
    issn = {0035-8711},
    doi = {10.1093/mnras/stac1196},
    url = {https://doi.org/10.1093/mnras/stac1196},
    eprint = {https://academic.oup.com/mnras/article-pdf/513/4/5000/43802653/stac1196.pdf},
}

@article{Guo2025,
doi = {10.3847/1538-4357/adeb85},
url = {https://doi.org/10.3847/1538-4357/adeb85},
year = {2025},
month = {aug},
publisher = {The American Astronomical Society},
volume = {990},
number = {1},
pages = {49},
author = {Guo, Minghao and Kim, Chang-Goo and Stone, James M.},
title = {Evolution of Supernova Remnants in a Cloudy Multiphase Interstellar Medium},
journal = {The Astrophysical Journal}
}

@article{Steinwandel2020,
    author = {Steinwandel, Ulrich P and Moster, Benjamin P and Naab, Thorsten and Hu, Chia-Yu and Walch, Stefanie},
    title = {Hot phase generation by supernovae in ISM simulations: resolution, chemistry, and thermal conduction},
    journal = {Monthly Notices of the Royal Astronomical Society},
    volume = {495},
    number = {1},
    pages = {1035-1060},
    year = {2020},
    month = {06},
    issn = {0035-8711},
    doi = {10.1093/mnras/staa821},
    url = {https://doi.org/10.1093/mnras/staa821},
    eprint = {https://academic.oup.com/mnras/article-pdf/495/1/1035/33244653/staa821.pdf},
}

@article{Quintana2026,
    author = {Quintana, Alexis L and Wright, Nicholas J and Kormann, Lilly A and Alves, João and Katz, David and Casamiquela, Laia and Matteo, Paola Di and Haywood, Misha and Laporte, Chervin},
    title = {A new Gaia census of OB associations within 1 kpc},
    journal = {Monthly Notices of the Royal Astronomical Society},
    volume = {549},
    number = {1},
    pages = {stag853},
    year = {2026},
    month = {06},
    issn = {0035-8711},
    doi = {10.1093/mnras/stag853},
    url = {https://doi.org/10.1093/mnras/stag853},
    eprint = {https://academic.oup.com/mnras/article-pdf/549/1/stag853/68247034/stag853.pdf},
}

@article{Ward2020,
    author = {Ward, Jacob L and Kruijssen, J M Diederik and Rix, Hans-Walter},
    title = {Not all stars form in clusters – Gaia-DR2 uncovers the origin of OB associations},
    journal = {Monthly Notices of the Royal Astronomical Society},
    volume = {495},
    number = {1},
    pages = {663-685},
    year = {2020},
    month = {06},
    issn = {0035-8711},
    doi = {10.1093/mnras/staa1056},
    url = {https://doi.org/10.1093/mnras/staa1056},
    eprint = {https://academic.oup.com/mnras/article-pdf/495/1/663/33240978/staa1056.pdf},
}

@ARTICLE{McKeeOstriker1977,
       author = {{McKee}, C.~F. and {Ostriker}, J.~P.},
        title = "{A theory of the interstellar medium: three components regulated by supernova explosions in an inhomogeneous substrate.}",
      journal = {\apj},
         year = 1977,
        month = nov,
       volume = {218},
        pages = {148-169},
          doi = {10.1086/155667},
       adsurl = {https://ui.adsabs.harvard.edu/abs/1977ApJ...218..148M}
}

@article{MacLow2004,
  title = {Control of star formation by supersonic turbulence},
  author = {Mac Low, Mordecai-Mark and Klessen, Ralf S.},
  journal = {Rev. Mod. Phys.},
  volume = {76},
  issue = {1},
  pages = {125--194},
  numpages = {0},
  year = {2004},
  month = {Jan},
  publisher = {American Physical Society},
  doi = {10.1103/RevModPhys.76.125},
  url = {https://link.aps.org/doi/10.1103/RevModPhys.76.125}
}

@article{Elmegreen2004,
   author = "Elmegreen, Bruce G. and Scalo, John",
   title = "Interstellar Turbulence I: Observations and Processes", 
   journal= "Annual Review of Astronomy and Astrophysics",
   year = "2004",
   volume = "42",
   number = "Volume 42, 2004",
   pages = "211-273",
   doi = "10.1146/annurev.astro.41.011802.094859",
   url = "https://www.annualreviews.org/content/journals/10.1146/annurev.astro.41.011802.094859",
   publisher = "Annual Reviews",
   issn = "1545-4282",
   type = "Journal Article",
  }

@article{Veilleux2005,
   author = "Veilleux, Sylvain and Cecil, Gerald and Bland-Hawthorn, Joss",
   title = "Galactic Winds", 
   journal= "Annual Review of Astronomy and Astrophysics",
   year = "2005",
   volume = "43",
   number = "Volume 43, 2005",
   pages = "769-826",
   doi = "10.1146/annurev.astro.43.072103.150610",
   url = "https://www.annualreviews.org/content/journals/10.1146/annurev.astro.43.072103.150610",
   publisher = "Annual Reviews",
   issn = "1545-4282",
   type = "Journal Article",
}

@article{Hopkins2014,
    author = {Hopkins, Philip F. and Kereš, Dušan and Oñorbe, José and Faucher-Giguère, Claude-André and Quataert, Eliot and Murray, Norman and Bullock, James S.},
    title = {Galaxies on FIRE (Feedback In Realistic Environments): stellar feedback explains cosmologically inefficient star formation},
    journal = {Monthly Notices of the Royal Astronomical Society},
    volume = {445},
    number = {1},
    pages = {581-603},
    year = {2014},
    month = {11},
    issn = {0035-8711},
    doi = {10.1093/mnras/stu1738},
    url = {https://doi.org/10.1093/mnras/stu1738},
    eprint = {https://academic.oup.com/mnras/article-pdf/445/1/581/18473138/stu1738.pdf},
}

@article{Naab2017,
   author = "Naab, Thorsten and Ostriker, Jeremiah P.",
   title = "Theoretical Challenges in Galaxy Formation", 
   journal= "Annual Review of Astronomy and Astrophysics",
   year = "2017",
   volume = "55",
   number = "Volume 55, 2017",
   pages = "59-109",
   doi = "10.1146/annurev-astro-081913-040019",
   url = "https://www.annualreviews.org/content/journals/10.1146/annurev-astro-081913-040019",
   publisher = "Annual Reviews",
   issn = "1545-4282",
   type = "Journal Article",
  }

@article{Martizzi2015,
    author = {Martizzi, Davide and Faucher-Giguère, Claude-André and Quataert, Eliot},
    title = {Supernova feedback in an inhomogeneous interstellar medium},
    journal = {Monthly Notices of the Royal Astronomical Society},
    volume = {450},
    number = {1},
    pages = {504-522},
    year = {2015},
    month = {06},
    issn = {0035-8711},
    doi = {10.1093/mnras/stv562},
    url = {https://doi.org/10.1093/mnras/stv562},
    eprint = {https://academic.oup.com/mnras/article-pdf/450/1/504/18510708/stv562.pdf},
}

@article{Navarro1993,
    author = {Navarro, Julio F. and White, Simon D. M.},
    title = {Simulations of dissipative galaxy formation in hierarchically clustering universes – I: Tests of the code},
    journal = {Monthly Notices of the Royal Astronomical Society},
    volume = {265},
    number = {2},
    pages = {271-300},
    year = {1993},
    month = {11},
    issn = {0035-8711},
    doi = {10.1093/mnras/265.2.271},
    url = {https://doi.org/10.1093/mnras/265.2.271},
    eprint = {https://academic.oup.com/mnras/article-pdf/265/2/271/4169946/mnras265-0271.pdf},
}

@article{Hopkins2018,
    author = {Hopkins, Philip F and Wetzel, Andrew and Kereš, Dušan and Faucher-Giguère, Claude-André and Quataert, Eliot and Boylan-Kolchin, Michael and Murray, Norman and Hayward, Christopher C and El-Badry, Kareem},
    title = {How to model supernovae in simulations of star and galaxy formation},
    journal = {Monthly Notices of the Royal Astronomical Society},
    volume = {477},
    number = {2},
    pages = {1578-1603},
    year = {2018},
    month = {06},
    issn = {0035-8711},
    doi = {10.1093/mnras/sty674},
    url = {https://doi.org/10.1093/mnras/sty674},
    eprint = {https://academic.oup.com/mnras/article-pdf/477/2/1578/25009747/sty674.pdf},
}

@article{Nomoto2013,
   author = "Nomoto, Ken'ichi and Kobayashi, Chiaki and Tominaga, Nozomu",
   title = "Nucleosynthesis in Stars and the Chemical Enrichment of Galaxies", 
   journal= "Annual Review of Astronomy and Astrophysics",
   year = "2013",
   volume = "51",
   number = "Volume 51, 2013",
   pages = "457-509",
   doi = "10.1146/annurev-astro-082812-140956",
   url = "https://www.annualreviews.org/content/journals/10.1146/annurev-astro-082812-140956",
   publisher = "Annual Reviews",
   issn = "1545-4282",
   type = "Journal Article",
}

@article{Taylor1950,
    author = {Taylor, Geoffrey Ingram},
    title = {The formation of a blast wave by a very intense explosion I. Theoretical discussion},
    journal = {Proceedings of the Royal Society of London. A. Mathematical and Physical Sciences},
    volume = {201},
    number = {1065},
    pages = {159-174},
    year = {1950},
    month = {03},
    issn = {0080-4630},
    doi = {10.1098/rspa.1950.0049},
    url = {https://doi.org/10.1098/rspa.1950.0049},
    eprint = {https://royalsocietypublishing.org/rspa/article-pdf/201/1065/159/44467/rspa.1950.0049.pdf},
}

@BOOK{Sedov1959,
       author = {{Sedov}, L.~I.},
        title = "{Similarity and Dimensional Methods in Mechanics}",
         year = 1959,
       adsurl = {https://ui.adsabs.harvard.edu/abs/1959sdmm.book.....S}
}

@ARTICLE{Woltjer1972,
       author = {{Woltjer}, L.},
        title = "{Supernova Remnants}",
      journal = {\araa},
         year = 1972,
        month = jan,
       volume = {10},
        pages = {129},
          doi = {10.1146/annurev.aa.10.090172.001021},
       adsurl = {https://ui.adsabs.harvard.edu/abs/1972ARA&A..10..129W}
}

@ARTICLE{Field1965,
       author = {{Field}, George B.},
        title = "{Thermal Instability.}",
      journal = {\apj},
         year = 1965,
        month = aug,
       volume = {142},
        pages = {531},
          doi = {10.1086/148317},
       adsurl = {https://ui.adsabs.harvard.edu/abs/1965ApJ...142..531F}
}

@ARTICLE{Field1969,
       author = {{Field}, G.~B. and {Goldsmith}, D.~W. and {Habing}, H.~J.},
        title = "{Cosmic-Ray Heating of the Interstellar Gas}",
      journal = {\apjl},
         year = 1969,
        month = mar,
       volume = {155},
        pages = {L149},
          doi = {10.1086/180324},
       adsurl = {https://ui.adsabs.harvard.edu/abs/1969ApJ...155L.149F}
}

@ARTICLE{Wolfire1995,
       author = {{Wolfire}, M.~G. and {Hollenbach}, D. and {McKee}, C.~F. and {Tielens}, A.~G.~G.~M. and {Bakes}, E.~L.~O.},
        title = "{The Neutral Atomic Phases of the Interstellar Medium}",
      journal = {\apj},
         year = 1995,
        month = apr,
       volume = {443},
        pages = {152},
          doi = {10.1086/175510},
       adsurl = {https://ui.adsabs.harvard.edu/abs/1995ApJ...443..152W}
}

@article{Kim2023,
doi = {10.3847/1538-4357/acbd3a},
url = {https://doi.org/10.3847/1538-4357/acbd3a},
year = {2023},
month = {mar},
publisher = {The American Astronomical Society},
volume = {946},
number = {1},
pages = {3},
author = {Kim, Chang-Goo and Kim, Jeong-Gyu and Gong, Munan and Ostriker, Eve C.},
title = {Introducing TIGRESS-NCR. I. Coregulation of the Multiphase Interstellar Medium and Star Formation Rates},
journal = {The Astrophysical Journal}
}

@article{Badjin2016,
    author = {Badjin, D. A. and Glazyrin, S. I. and Manukovskiy, K. V. and Blinnikov, S. I.},
    title = {On physical and numerical instabilities arising in simulations of non-stationary radiatively cooling shocks},
    journal = {Monthly Notices of the Royal Astronomical Society},
    volume = {459},
    number = {2},
    pages = {2188-2211},
    year = {2016},
    month = {06},
    issn = {0035-8711},
    doi = {10.1093/mnras/stw790},
    url = {https://doi.org/10.1093/mnras/stw790},
    eprint = {https://academic.oup.com/mnras/article-pdf/459/2/2188/13772562/stw790.pdf},
}

@article{Yadav2017,
    author = {Yadav, Naveen and Mukherjee, Dipanjan and Sharma, Prateek and Nath, Biman B.},
    title = {How multiple supernovae overlap to form superbubbles},
    journal = {Monthly Notices of the Royal Astronomical Society},
    volume = {465},
    number = {2},
    pages = {1720-1740},
    year = {2017},
    month = {02},
    issn = {0035-8711},
    doi = {10.1093/mnras/stw2522},
    url = {https://doi.org/10.1093/mnras/stw2522},
    eprint = {https://academic.oup.com/mnras/article-pdf/465/2/1720/8390631/stw2522.pdf},
}

@article{Lancaster2021,
doi = {10.3847/1538-4357/abf8ac},
url = {https://doi.org/10.3847/1538-4357/abf8ac},
year = {2021},
month = {jun},
publisher = {The American Astronomical Society},
volume = {914},
number = {2},
pages = {90},
author = {Lancaster, Lachlan and Ostriker, Eve C. and Kim, Jeong-Gyu and Kim, Chang-Goo},
title = {Efficiently Cooled Stellar Wind Bubbles in Turbulent Clouds. II. Validation of Theory with Hydrodynamic Simulations},
journal = {The Astrophysical Journal}
}

@article{Fierlinger2016,
    author = {Fierlinger, Katharina M. and Burkert, Andreas and Ntormousi, Evangelia and Fierlinger, Peter and Schartmann, Marc and Ballone, Alessandro and Krause, Martin G. H. and Diehl, Roland},
    title = {Stellar feedback efficiencies: supernovae versus stellar winds},
    journal = {Monthly Notices of the Royal Astronomical Society},
    volume = {456},
    number = {1},
    pages = {710-730},
    year = {2016},
    month = {02},
    issn = {0035-8711},
    doi = {10.1093/mnras/stv2699},
    url = {https://doi.org/10.1093/mnras/stv2699},
    eprint = {https://academic.oup.com/mnras/article-pdf/456/1/710/3707016/stv2699.pdf},
}

@article{Braginskii1965,
       author = {{Braginskii}, S.~I.},
        title = "{Transport Processes in a Plasma}",
      journal = {Reviews of Plasma Physics},
         year = 1965,
        month = jan,
       volume = {1},
        pages = {205},
       adsurl = {https://ui.adsabs.harvard.edu/abs/1965RvPP....1..205B}
}

@article{Ntormousi2017,
	author = {Ntormousi, Evangelia and Dawson, Joanne R. and Hennebelle, Patrick and Fierlinger, Katharina},
	title = {The role of magnetic fields in the structure and interaction of supershells},
	DOI= "10.1051/0004-6361/201629268",
	url= "https://doi.org/10.1051/0004-6361/201629268",
	journal = {A\&A},
	year = 2017,
	volume = 599,
	pages = "A94",
}

@misc{kocjan2026,
      title={Shock-heated Away: The Impact of Radiative Cooling on Gas-Phase Transitions in Supernova Remnants}, 
      author={Zuzanna Kocjan and Benedikt Diemer and Vadim A. Semenov and Shmuel Bialy and Uri Malamud},
      year={2026},
      eprint={2608.28747},
      archivePrefix={arXiv},
      primaryClass={astro-ph.GA},
      url={https://arxiv.org/abs/2608.28747}, 
}

@ARTICLE{Dekel1986,
       author = {{Dekel}, A. and {Silk}, J.},
        title = "{The Origin of Dwarf Galaxies, Cold Dark Matter, and Biased Galaxy Formation}",
      journal = {\apj},
         year = 1986,
        month = apr,
       volume = {303},
        pages = {39},
          doi = {10.1086/164050},
       adsurl = {https://scixplorer.org/abs/1986ApJ...303...39D}
}

@article{OstrikerMcKee1988,
  title = {Astrophysical blastwaves},
  author = {Ostriker, Jeremiah P. and McKee, Christopher F.},
  journal = {Rev. Mod. Phys.},
  volume = {60},
  issue = {1},
  pages = {1--68},
  numpages = {0},
  year = {1988},
  month = {Jan},
  publisher = {American Physical Society},
  doi = {10.1103/RevModPhys.60.1},
  url = {https://link.aps.org/doi/10.1103/RevModPhys.60.1}
}

@misc{bieri2025,
      title={Unveiling the Impact of Cosmic Rays on the Disc Sizes and Outflows from Dwarf Scales to Galaxy Groups}, 
      author={Rebekka Bieri and Rüdiger Pakmor and Freeke van de Voort and Rosie Y. Talbot and Maria Werhahn and Christoph Pfrommer and Volker Springel},
      year={2025},
      eprint={2509.07124},
      archivePrefix={arXiv},
      primaryClass={astro-ph.GA},
      url={https://arxiv.org/abs/2509.07124}, 
}

@ARTICLE{CowieMcKee1981,
       author = {{Cowie}, L.~L. and {McKee}, C.~F. and {Ostriker}, J.~P.},
        title = "{Supernova remnant revolution in an inhomogeneous medium. I - Numerical models.}",
      journal = {\apj},
         year = 1981,
        month = aug,
       volume = {247},
        pages = {908-924},
          doi = {10.1086/159100},
       adsurl = {https://scixplorer.org/abs/1981ApJ...247..908C}
}

@article{Tumlinson2017,
   title={The Circumgalactic Medium},
   volume={55},
   ISSN={1545-4282},
   url={http://dx.doi.org/10.1146/annurev-astro-091916-055240},
   DOI={10.1146/annurev-astro-091916-055240},
   number={1},
   journal={Annual Review of Astronomy and Astrophysics},
   publisher={Annual Reviews},
   author={Tumlinson, Jason and Peeples, Molly S. and Werk, Jessica K.},
   year={2017},
   month=Aug, pages={389–432}}
\bibliographystyle{aasjournalv7}

\end{document}